\pdfoutput=1
\documentclass[a4paper,11pt]{article}
\usepackage{jheppub}
\makeatletter\gdef\@fpheader{}\makeatother
\usepackage{bm,amsthm}
\graphicspath{{figures/}}
\usepackage{tikz}
\newcommand{\runin}{\par\addvspace{\medskipamount}\noindent}
\theoremstyle{plain}
\newtheorem{proposition}{Proposition}
\theoremstyle{remark}

\preprint{KUNS-3145}

\title{\boldmath Vector-Vector Perturbations of Higher-Dimensional Kerr-AdS Black Holes}

\author[a]{Tsuyoshi Houri,}
\author[b]{Norihiro Tanahashi}
\author[c]{and Yukinori Yasui}

\affiliation[a]{National Institute of Technology, Maizuru College, Maizuru, Kyoto 625-8511, Japan}
\affiliation[b]{Department of Physics, Kyoto University, Kyoto 606-8502, Japan}
\affiliation[c]{Osaka Central Advanced Mathematical Institute (OCAMI), Osaka Metropolitan University, Osaka 558-8585, Japan}

\emailAdd{t.houri@maizuru-ct.ac.jp}
\emailAdd{tanahashi@gauge.scphys.kyoto-u.ac.jp}
\emailAdd{yukinori.yasui@mpg.setsunan.ac.jp}%

\abstract{
When the rotation parameters of a higher-dimensional Kerr-AdS black hole form two or
more groups of equal values, the metric contains a complex projective space
${\mathbb C}P^{m_i}$ for each group. The gravitational perturbations then include a sector
with no counterpart when all the angular momenta are equal: the vector-vector
perturbations, whose components carry one index on each of two different
${\mathbb C}P^{m_i}$. We show that these perturbations decouple and separate: their equation
reduces to a single master equation with a potential of St\"{a}ckel form. We then study the
smallest even-dimensional case, the ten-dimensional black hole with two pairs of equal
rotation parameters. For vanishing cosmological constant we find no instability
up to and including extremality. We also evaluate the superradiant amplification of the vector-vector modes
numerically and find it small, comparable to that of tensor modes with a similar superradiant window. In anti-de Sitter space we locate the onset of the superradiant instability. For the
co-rotating modes it is fixed to good accuracy by a normal mode of anti-de Sitter space, from
small black holes up to extremal ones. Counter-rotating modes need a faster rotation, and the lowest of
them destabilize only very small black holes. Modes of higher azimuthal number are expected to
destabilize every black hole that rotates faster than light on the conformal boundary. For vanishing
cosmological constant we also find that a tower of zero-damped modes modulates the
co-rotating modes near extremality, following a heuristic law that holds for the Kerr black
hole as well.
}

\begin{document}
\maketitle

\section{Introduction}\label{sec:Intro}

The classical stability of higher-dimensional black holes (BHs) has been studied extensively
(see~\cite{EmparanReallLRR} for a review). The Schwarzschild-Tangherlini black hole is
stable~\cite{KodamaIshibashi,IshibashiKodama}. The rotating black holes of Myers and
Perry~\cite{MyersPerry}, by contrast, were argued to become unstable at large rotation~%
\cite{EmparanMyers}, and instabilities have been found for a single
spin~\cite{DFMSE,DFMS,ShibataYoshino5D,ShibataYoshino,FKLT} (see also~\cite{KKZflat,DHS}).
Unlike those of the Kerr black hole~\cite{Teukolsky1973}, the gravitational
perturbations of these black holes obey in general coupled partial differential equations.
There is no counterpart of the Teukolsky equation~\cite{DurkeeReallCQG,Santos}.

Progress has therefore come from black holes with enhanced symmetry. When all the angular
momenta are equal in odd dimensions, the metric depends on a single coordinate and is a
fibration over a complex projective space ${\mathbb C}P^N$. Decomposed by their behavior
on ${\mathbb C}P^N$, the perturbations then reduce to ordinary differential equations~\cite{DFMR}.
Kunduri, Lucietti and Reall~\cite{KLR} showed that the tensor perturbations, those with both
indices on ${\mathbb C}P^N$, obey a single ordinary differential equation. They found no
evidence of an instability for vanishing cosmological constant. The other perturbations reduce to coupled ordinary
differential equations~\cite{MurataSodaNote,MurataSoda,DFMR}. Their study revealed instabilities of
rapidly rotating black holes~\cite{DFMR,HartnettSantos} (see
also~\cite{DHS,EST,DMS,SuzukiTomizawa}). Near extremality, a violation of the effective
Breitenlohner-Freedman bound of the near-horizon geometry by axisymmetric perturbations was conjectured to imply an
instability~\cite{DurkeeReall}, and this was proved in an extended form~\cite{HollandsIshibashi}.
Extremal Myers-Perry black holes with equal angular momenta violate the bound in six or more dimensions~\cite{DurkeeReall,TanahashiMurata}.

In anti-de Sitter space a rotating black hole is also subject to the superradiant
instability, which cannot occur when the horizon rotates no faster than light on the
conformal boundary~\cite{HawkingReall}. It was found for small Kerr-anti-de Sitter black
holes~\cite{CardosoDias2004,CDY} and in higher dimensions~%
\cite{KKZAdS,DeliceDurgut,MurataAdS}. For the tensor perturbations of the black
holes with equal angular momenta, Kunduri, Lucietti and Reall~\cite{KLR} found that it sets in
as soon as the horizon rotates faster than light on the boundary. Its onsets have been mapped in four and five
dimensions~\cite{CardosoDiasHartnettLehnerSantos}. More generally, every black hole that
rotates this fast is unstable in the sense of a negative canonical energy~\cite{GHIW},
and black holes with a single Killing vector field branch from the onset~%
\cite{DSW,IshiiMurata}.

Separation of variables extends in part to higher dimensions through the hidden symmetry of
the Kerr-NUT-(A)dS spacetimes~\cite{FKKreview}, for the Klein-Gordon~\cite{FKK} and the
Maxwell~\cite{LuninMaxwell,KFK,SymOp} equations. For gravitational perturbations, Oota and
Yasui~\cite{OotaYasui} showed that a class of tensor perturbations of the generalized
Kerr-NUT-de Sitter spacetime~\cite{HOY} separates into equations of Fuchs type.
Lunin~\cite{Lunin} showed that several polarizations of gravitational waves in the
Myers-Perry geometry separate when at least one rotation parameter vanishes, and
Santos~\cite{Santos} recently found that the scalar-type perturbations of the singly spinning
Myers-Perry black hole that are invariant under the rotations of the transverse sphere
separate even though they do not decouple. In four dimensions, the equations of spin-2 fields
on Kerr-NUT-(A)dS spacetimes have recently been separated directly for the metric
perturbation, with an extension to all dimensions announced~\cite{GSW}.

Between the black holes with equal angular momenta and the general ones lie those whose
rotation parameters are partially equal, such as the seven-dimensional black hole
of~\cite{DMS}. In $D=2n'$ dimensions, $n'-1$ parameters take $n-1$ distinct values $\xi_i$,
each repeated $m_i+1$ times. The metric then contains a factor ${\mathbb C}P^{m_i}$ for every
group, and its isometry group contains $SU(m_i+1)$ for each of them
(Sec.~\ref{sec:Background}; see also~\cite{PolaskovaKrtous}). A perturbation that deforms only these factors can
carry both of its indices on one of them --- the tensor perturbations of~%
\cite{KLR,OotaYasui} --- or one index on each of two different ones. We call the latter
{\it vector-vector} (VV) perturbations, $h_{(i,\alpha_i),(j,\beta_j)}$ with $i\ne j$. They
exist only when there are at least two groups, so that the smallest examples are in ten
(even) and nine (odd) dimensions. They have no analog for the black hole with all
angular momenta equal, whose metric contains a single ${\mathbb C}P^N$.

In this paper we show that the VV perturbations decouple and separate
(Proposition~\ref{prop:VVMaster}). Their equation reduces to a master equation on the
$2n$-dimensional fiber of the bundle structure of the background, with a potential of
St\"{a}ckel form, and the separation follows from that form rather than being assumed. The
resulting angular equations are Fuchsian
for $\lambda\ne0$.
Their indices at the axes (App.~\ref{sec:Indices}), together with the behavior of the
radial equation at the horizon and at infinity, fix the boundary conditions of the problems we solve. The framework behind this result, which
treats the tensor and the VV perturbations together, is developed in a companion paper~%
\cite{Fpaper}. Here we give what is needed for the VV perturbations, in even dimensions.
The VV perturbations decouple and separate in odd dimensions as well, as shown
in~\cite{Fpaper}.

We then use the equations to study the smallest even-dimensional case, $D=10$ with two pairs
of equal rotation parameters, on two families of black holes with a fixed ratio of the
rotation parameters. We consider the lowest co-rotating and counter-rotating modes together
with several higher modes, in the sector of angular solutions without nodes. For vanishing
cosmological constant the fundamental quasinormal modes stay damped up to and including the
extremal BH, which we compute directly. Near extremality a separate tower of zero-damped
modes appears, whose damping rates vanish with the surface gravity. As these modes pass the
fundamental co-rotating modes they modulate them. We obtain the law of this
modulation from a heuristic argument, and it describes the Kerr black hole as well (App.~\ref{sec:Modulation}). The
superradiant amplification is small, at most about $3\times10^{-3}$ in energy.

In anti-de Sitter space a mode becomes superradiantly unstable once its superradiant
bound $\omega_{\rm SR}$ reaches, up to a small correction, the lowest normal mode of anti-de
Sitter space with the same quantum numbers. For the co-rotating modes with equal azimuthal numbers this sets a threshold
of the mean angular velocity of the horizon, and at every size of the BH the onset lies
within about $1\%$ of it. Counter-rotating modes need a faster rotation, and the lowest of
them are unstable only for very small BHs, which the co-rotating modes already
destabilize. As the azimuthal number grows, the thresholds of the co-rotating modes
approach $1/\xi_0$. Every nearly extremal BH of the two families is therefore unstable
to sufficiently high co-rotating modes. For the largest BHs of either family this
conclusion rests on an argument rather than on computed modes (App.~\ref{sec:LargeQ}).
Modes with unequal azimuthal numbers are expected to extend the instability to every BH
that rotates faster than light on the conformal boundary, the bound of Hawking and
Reall~\cite{HawkingReall}, as the tensor modes do for equal angular
momenta~\cite{KLR}.

Section~\ref{sec:Background} reviews the background, Sec.~\ref{sec:VV} derives and
separates the VV equation, Sec.~\ref{sec:TenD} writes out the ten-dimensional case,
Sec.~\ref{sec:Numerics} gives the numerical results and Sec.~\ref{sec:Summary} summarizes
them. The derivation of the master equation is sketched in App.~\ref{sec:Derivation} and
the indices are computed in App.~\ref{sec:Indices}. Appendix~\ref{sec:Method} describes
the numerical method and its checks, together with the amplification of the Kerr black hole
used for comparison. Appendix~\ref{sec:Modulation} analyzes the zero-damped modes and the
modulation of the fundamental modes, and compares them with those of the Kerr black hole.
Appendix~\ref{sec:LargeQ} treats the onsets at large azimuthal number: for small BHs, for
BHs of finite size, and in the throat of nearly extremal BHs.

\section{Kerr-AdS metric in even dimensions}\label{sec:Background}

We consider the Kerr-AdS metric~\cite{GLPP,GLPPPRL}\footnote{By Kerr-AdS we mean $\lambda\le0$, the asymptotically flat case $\lambda=0$ included. For $\lambda>0$ the same metric describes the Kerr-de Sitter BHs~\cite{GLPP}, whose horizon $r_h$ is then the second largest root of $F$ in~\eqref{Fr}, the largest being the cosmological horizon. The decoupling and separation of Sec.~\ref{sec:VV} hold without change; only the boundary condition at large $r$ is replaced by one at the cosmological horizon.} in $D=2n'$ dimensions with vanishing NUT parameters,
$Ric({\bm g})=(D-1)\lambda{\bm g}$, whose $n'-1$ rotation parameters take $n-1$ distinct
nonzero values $0<\xi_1<\dots<\xi_{n-1}$, the value $\xi_i$ being taken $m_i+1$ times, so
that
\begin{equation}\label{Dimension}
 n'=n+|m| \,, \qquad |m|=\sum_{i=1}^{n-1}m_i \,.
\end{equation}
In the coordinates of Chen, L\"{u} and Pope~\cite{ChenLuPope}, adapted to the groups~%
\cite{OotaYasui}, the metric is
\begin{eqnarray}
{\bm g}&=&\sum_{\mu=1}^{n-1}\frac{dx_\mu^2}{P_\mu}-\frac{dr^2}{P_n}
+\sum_{\mu=1}^{n-1}P_\mu\Bigl(\sum_{i=0}^{n-1}\sigma^{(i)}_\mu{\bm\theta}_i\Bigr)^2
\nonumber\\
& &+P_n\Bigl(\sum_{i=0}^{n-1}\sigma^{(i)}_n{\bm\theta}_i\Bigr)^2
+\sum_{i=1}^{n-1}\Bigl(-C_i(r^2+\xi_i^2)\prod_{\mu=1}^{n-1}(x_\mu^2-\xi_i^2)\Bigr)
{\bm g}_{(i)} \,, \label{Metric}
\end{eqnarray}
where ${\bm g}_{(i)}$ is the Fubini-Study metric on the $i$-th ${\mathbb C}P^{m_i}$, normalized
to $Ric({\bm g}_{(i)})=2(m_i+1){\bm g}_{(i)}$, with K\"{a}hler form
${\bm\Omega}_{(i)}=d{\bm A}_{(i)}$.
The metric functions are 
\begin{equation}
P_\mu=X_\mu/U_\mu    
\end{equation}
with
\begin{eqnarray}
 U_\mu&=&(x_\mu^2+r^2)\prod_{\nu=1,\nu\ne\mu}^{n-1}(x_\mu^2-x_\nu^2) \,, \qquad \mu=1,\dots,n-1 \,,
 \label{Umu}\\
 U_n&=&(-1)^{n-1}\prod_{\nu=1}^{n-1}(r^2+x_\nu^2) \,, \label{Un}\\
 X_\mu&=&-(1+\lambda x_\mu^2)\prod_{j=1}^{n-1}(x_\mu^2-\xi_j^2) \,, \qquad \mu=1,\dots,n-1 \,,
 \label{Xmu}\\
 X_n&=&\frac{(-1)^nF(r)}{\prod_{j=1}^{n-1}(r^2+\xi_j^2)^{m_j}} \,, \label{Xn}\\
 F(r)&=&-2Mr+(1-\lambda r^2)\prod_{j=1}^{n-1}(r^2+\xi_j^2)^{m_j+1} \,, \label{Fr}
\end{eqnarray}
the $\sigma^{(i)}_\mu$ are the elementary symmetric polynomials of degree $i$ in
$x_1^2,\dots,x_{n-1}^2,-r^2$ with $x_\mu^2$ omitted ($\sigma^{(i)}_n$: with $-r^2$
omitted),
and
\begin{equation}\label{Theta}
 {\bm\theta}_i=\sum_{k=0}^{n-1}(-1)^{n-i}\xi_k^{2(n-i)-1}C_k\bigl(d\psi_k-2{\bm A}_{(k)}\bigr) \,,
\end{equation}
where $\xi_0^2\equiv-1/\lambda$, $\psi_0\equiv t/\xi_0$ and ${\bm A}_{(0)}\equiv0$,
with the constants
\begin{equation}\label{Constants}
 C_0=\frac{\lambda^{n-1}}{\prod_{j=1}^{n-1}(1+\lambda\xi_j^2)} \,, \qquad
 C_i=\frac{(-1)^n}{\xi_i^2(1+\lambda\xi_i^2)\prod_{j\ne i}(\xi_i^2-\xi_j^2)} \,.
\end{equation}
The coordinates $\psi_i$ are azimuthal angles of period $2\pi$ and $t$ is the time. The
polar coordinates range over $-\xi_1\le x_1\le\xi_1\le x_2\le\dots\le x_{n-1}\le\xi_{n-1}$; the
values $x_\mu=\pm\xi_j$ are axes on which the sphere $S^{2m_j+1}$, the Hopf fibration over
${\mathbb C}P^{m_j}$, shrinks smoothly, the constants $C_i$ being exactly those for which
there is no conical singularity. The horizon $r=r_h$ is the largest root of
$F$; its generator, angular velocities and surface gravity are
\begin{equation}\label{Horizon}
 \partial_t+\sum_{j=1}^{n-1}\Omega^{\rm H}_j\partial_{\psi_j} \,, \qquad
 \Omega^{\rm H}_j=\frac{\xi_j(1-\lambda r_h^2)}{r_h^2+\xi_j^2} \,, \qquad
 \kappa=\frac{F'(r_h)}{2\prod_j(r_h^2+\xi_j^2)^{m_j+1}} \,,
\end{equation}
and the BH is extremal when $r_h$ is a double root of $F$.

When every $m_i$ vanishes, \eqref{Metric} is the general Kerr-AdS metric. When some
$m_i\ge1$, the isometry group contains $SU(m_i+1)$ for each such group, and the background
is an associated bundle over $B={\mathbb C}P^{m_1}\times\dots\times{\mathbb C}P^{m_{n-1}}$ whose
fiber ${\mathcal F}$ is the $2n$-dimensional off-shell Kerr-NUT-(A)dS space spanned by
$x_\mu$, $r$, $t$ and $\psi_i$; the ${\bm A}_{(i)}$ are the connections that glue the fibers
together. In the Euclideanized coordinates $r=\sqrt{-1}\,x_n$ the base part of
\eqref{Metric} is $\sum_if^{(i)}{\bm g}_{(i)}$ with the warp functions
\begin{equation}\label{Warp}
 f^{(i)}=C_i\prod_{\mu=1}^{n}(x_\mu^2-\xi_i^2) \,,
\end{equation}
whose product over $\mu$ runs to $n$. This structure is what makes the separation work.

\section{Vector-vector perturbations}\label{sec:VV}

\subsection{The ansatz}

We consider transverse traceless perturbations, $\nabla^Ah_{AB}=0=h^A{}_A$, for which the
linearized Einstein equation reads
\begin{equation}\label{Lichnerowicz}
 \Delta_Lh_{AB}=2(D-1)\lambda h_{AB} \,,
\end{equation}
with $\Delta_Lh_{AB}=-\nabla^C\nabla_Ch_{AB}-2R_A{}^C{}_B{}^Dh_{CD}+2(D-1)\lambda h_{AB}$.
In an orthonormal frame adapted to \eqref{Metric},
$\{{\bm e}^\mu,{\bm e}^{\hat\mu},{\bm e}^{\alpha_i}_{(i)}\}$ with $\mu=1,\dots,n$ and
$\alpha_i=1,\dots,2m_i$,
\begin{equation}\label{Frame}
 {\bm e}^\mu=\frac{dx_\mu}{\sqrt{P_\mu}} \,, \qquad
 {\bm e}^{\hat\mu}=\sqrt{P_\mu}\sum_{i=0}^{n-1}\sigma^{(i)}_\mu{\bm\theta}_i \,, \qquad
 {\bm e}^{\alpha_i}_{(i)}=\sqrt{f^{(i)}}\,\tilde{\bm e}^{\alpha_i}_{(i)} \,,
\end{equation}
where $x_n=-\sqrt{-1}\,r$ and $\tilde{\bm e}^{\alpha_i}_{(i)}$ is an orthonormal frame of
${\mathbb C}P^{m_i}$, so that
${\bm g}=\sum_{\mu=1}^n({\bm e}^\mu\otimes{\bm e}^\mu+{\bm e}^{\hat\mu}\otimes{\bm e}^{\hat\mu})
+\sum_if^{(i)}{\bm g}_{(i)}$.
The VV perturbations are defined as the
components $h_{(i,\alpha_i),(j,\beta_j)}$ ($i\ne j$)
with all other components set to zero.\footnote{This mode decouples from modes of other types, such as the tensor and scalar modes on ${\mathbb C}P^{m_i}$, and also the vector-vector modes with different $i$ and $j$.}
They exist when $m_i,m_j\ge1$, and we take
\begin{equation}\label{VVAnsatz}
 h_{(i,\alpha_i),(j,\beta_j)}={\rm Re}\Bigl[\Phi(x_1,\dots,x_n)\,e^{-i\omega t}
 \prod_{k=1}^{n-1}e^{in_k\psi_k}\,{\mathbb V}^{(i)}_{\alpha_i}{\mathbb V}^{(j)}_{\beta_j}
 \prod_{k\ne i,j}{\mathbb S}^{(k)}\Bigr] \,,
\end{equation}
where $\Phi$ is a function on the fiber, {\it not} assumed to be a product. Here
${\mathbb V}^{(i)}$ is a gauged vector harmonic on ${\mathbb C}P^{m_i}$: a vector field
of Hopf charge $Q_i=-n_i$ (we also call the $n_i$ the azimuthal numbers of the mode, after the angles $\psi_i$), transverse, of definite complex type
$\epsilon_i=\pm1$ (type $(1,0)$ or $(0,1)$), and an eigenfunction of the gauged Laplacian,
\begin{equation}\label{VectorHarmonic}
 -{\mathcal D}^a{\mathcal D}_a{\mathbb V}^{(i)}=E^{(i)}_v{\mathbb V}^{(i)} \,, \qquad
 E^{(i)}_v=\ell_i(\ell_i+2m_i)-3-Q_i^2+2\epsilon_iQ_i \,,
\end{equation}
with $\ell_i=1+|Q_i-2\epsilon_i|+2k$, $k=0,1,\dots$~\cite{Folland,CCMS}.%
\footnote{In the physics literature, special cases of \eqref{VectorHarmonic} were known before: for $Q_i=0$ it is the
spectrum of the transverse vector harmonics on ${\mathbb C}P^{m_i}$ used by Durkee and Reall~%
\cite{DurkeeReall} (their Eq.~(B.46)), and for charged vectors on ${\mathbb C}P^2$ it was obtained
by Dias, Hartnett and Santos~\cite{DHS} (Eq.~(4.11) of the journal version, which is \eqref{VectorHarmonic}
with their $m\epsilon$ replaced by $-Q_i\epsilon_i$ and $\ell_i=2\kappa+|2+m\epsilon|+1$, $\kappa=0,1,\dots$).
The charged spectrum for every $m_i$
follows from
Folland's analysis of the tangential Cauchy-Riemann complex on $S^{2m_i+1}$~%
\cite{Folland,CCMS}.
See also~\cite{HTY}.}
This tower holds for
$m_i\ge2$; on ${\mathbb C}P^1$ only the level $k=0$ with $\epsilon_i={\rm sgn}(Q_i)$ and
$|Q_i|\ge2$ survives~%
\cite{Weinberg};
${\mathbb S}^{(k)}$ is a
gauged scalar harmonic on each remaining factor, with eigenvalue
$E^{(k)}_s=\ell_k(\ell_k+2m_k)-n_k^2$, $\ell_k=|n_k|,|n_k|+2,\dots$; the Hopf charge $Q_k=-n_k$ enters only through $Q_k^2=n_k^2$. Our conventions for $\epsilon_i$ and $Q_i$ extend those
of~\cite{KLR} for tensors to vectors: $Q_i$ is their charge $m$, and $\epsilon_i=+1$ corresponds to type
$(1,0)$, just as their $\epsilon=+1$ corresponds to type $(2,0)$. The physical perturbation is the real part; the conjugate mode,
$(\epsilon_i,n_k,\omega)\to(-\epsilon_i,-n_k,-\bar\omega)$, gives nothing new.

\subsection{The master equation and its separation}

Write ${\bm e}_\mu=\sqrt{P_\mu}\,\partial/\partial x_\mu$ and ${\bm e}_{\hat\mu}$ for the frame
vectors dual to ${\bm e}^\mu$ and ${\bm e}^{\hat\mu}$ of \eqref{Frame},
$\nabla^2_{\mathcal F}$ for the scalar Laplacian of the fiber, and
\begin{equation}\label{Twist}
 {\bm v}^{(i)}=\sum_{\mu=1}^nv^{(i)}_{\hat\mu}\,{\bm e}^{\hat\mu} \,, \qquad
 v^{(i)}_{\hat\mu}=\frac{\xi_i\sqrt{P_\mu}}{x_\mu^2-\xi_i^2}
\end{equation}
for the twist of the $i$-th factor, the 1-form through which
${\bm\Omega}_{(i)}$ enters the curvature of the background: the connection
1-forms that join the base to the fiber along ${\bm e}^{\hat\mu}$ are
$\omega_{(i,\alpha_i),\hat\mu}=v^{(i)}_{\hat\mu}\tilde J^{(i)}_{\alpha_i\beta_i}{\bm e}^{\beta_i}_{(i)}$,
with $\tilde J^{(i)}$ the complex structure of ${\mathbb C}P^{m_i}$.

\begin{proposition}\label{prop:VVMaster}
For the perturbation \eqref{VVAnsatz}, the linearized Einstein equation~%
\eqref{Lichnerowicz} reduces to the master equation
\begin{equation}\label{MasterEquation}
 {\mathcal E}_W\Phi\equiv-\nabla_{\mathcal F}^2\Phi
 -2\sum_{k=1}^{n-1}m_k\left({\bm e}_\mu\log\sqrt{f^{(k)}}\right){\bm e}_\mu\Phi+W\Phi=0
\end{equation}
on the fiber (a repeated $\mu$ summed over $1,\dots,n$), with the potential
\begin{eqnarray}
 W&=&2\sqrt{-1}\left(\epsilon_i{\bm v}_{(i)}+\epsilon_j{\bm v}_{(j)}\right)
 +2\left(\|{\bm v}_{(i)}\|^2+\|{\bm v}_{(j)}\|^2\right)
 -4\epsilon_i\epsilon_j\langle {\bm v}_{(i)},{\bm v}_{(j)}\rangle \nonumber\\
 & &+\frac{E^{(i)}_v}{f^{(i)}}+\frac{E^{(j)}_v}{f^{(j)}}
 +\sum_{k\ne i,j}\frac{E^{(k)}_s}{f^{(k)}}
 +\left({\bm e}_\mu\log\sqrt{f^{(i)}}-{\bm e}_\mu\log\sqrt{f^{(j)}}\right)^2 \,, \label{WVV}
\end{eqnarray}
where ${\bm v}_{(i)}=\sum_\mu v^{(i)}_{\hat\mu} {\bm e}_{\hat\mu}$ is the vector dual to the twist,
$\langle {\bm v}_{(i)},{\bm v}_{(j)}\rangle \equiv \sum_\mu v^{(i)}_{\hat\mu}v^{(j)}_{\hat\mu}$, and $\|{\bm v}_{(i)}\|^2 \equiv \langle {\bm v}_{(i)},{\bm v}_{(i)}\rangle$.
On the Killing phases ${\bm v}_{(i)}$ acts by multiplication (App.~\ref{sec:Derivation}),
so that $W$ is a function on the fiber.
The potential is of St\"{a}ckel form, $W=\sum_{\mu=1}^n{\mathcal U}_\mu(x_\mu)P_\mu$, each
${\mathcal U}_\mu$ a function of $x_\mu$ alone (not to be confused with the metric functions
$U_\mu$ of \eqref{Umu}), so the
solutions with given phases are spanned by the products
$\Phi=\prod_{\mu=1}^n\Phi_\mu(x_\mu)$, each factor obeying
\begin{equation}\label{SeparatedEquation}
 \frac{d^2\Phi_\mu}{dx_\mu^2}
 +\left(\frac{X_\mu'}{X_\mu}+\sum_{k=1}^{n-1}\frac{2m_kx_\mu}{x_\mu^2-\xi_k^2}\right)\frac{d\Phi_\mu}{dx_\mu}
 +V_\mu\Phi_\mu=0 \,, \qquad \mu=1,\dots,n \,,
\end{equation}
with the potential
\begin{eqnarray}
 V_\mu&=&-\left(\frac{\prod_{k}(x_\mu^2-\xi_k^2)}{X_\mu}\right)^2
 \left(\omega+(1+\lambda x_\mu^2)\sum_{k=1}^{n-1}\frac{\xi_kn_k}{x_\mu^2-\xi_k^2}\right)^2
 \nonumber\\
 & &+\frac{1}{X_\mu}\sum_{l=0}^{n-2}b_lx_\mu^{2l}
 +\frac{1}{X_\mu}\sum_{k=1}^{n-1}\frac{(1+\lambda\xi_k^2)\xi_k^2u_k\,E^{(k)}}{x_\mu^2-\xi_k^2} \nonumber\\
 & &-\frac{x_\mu^2+2\xi_i^2}{(x_\mu^2-\xi_i^2)^2}-\frac{x_\mu^2+2\xi_j^2}{(x_\mu^2-\xi_j^2)^2}
 +\frac{2x_\mu^2+4\epsilon_i\epsilon_j\xi_i\xi_j}{(x_\mu^2-\xi_i^2)(x_\mu^2-\xi_j^2)} \nonumber\\
 & &+2\left(\frac{\epsilon_i\xi_i}{x_\mu^2-\xi_i^2}+\frac{\epsilon_j\xi_j}{x_\mu^2-\xi_j^2}\right)
 \frac{\prod_k(x_\mu^2-\xi_k^2)}{X_\mu}
 \left(\omega+(1+\lambda x_\mu^2)\sum_{k=1}^{n-1}\frac{\xi_kn_k}{x_\mu^2-\xi_k^2}\right) \,.
 \label{VVPotential}
\end{eqnarray}
Here, $u_k=\prod_{l\ne k}(\xi_k^2-\xi_l^2)$, $E^{(k)}$ stands for $E^{(k)}_v$ when $k=i,j$ and
for $E^{(k)}_s$ otherwise, and the $n-1$ constants $b_l$ are separation constants.
The potential $V_\mu$ of the separated equation is not a component of $W$: it is
$V_\mu=Z^{(0)}_\mu-{\mathcal U}_\mu$, where $Z^{(0)}_\mu$, the potential of a massless scalar field
with every $E^{(k)}$ set to zero, is the first term of \eqref{VVPotential} together with the
$b_l$ term.
\end{proposition}

The derivation is sketched in App.~\ref{sec:Derivation}; the full computation, with
the tensor perturbations treated alongside, is in~\cite{Fpaper}. Two features stand out.
First, the separation is not an ansatz: it follows from the St\"{a}ckel form of $W$, which
holds because $1/f^{(k)}$ and the twist terms are sums over $\mu$ of $P_\mu$ times
functions of $x_\mu$ alone. Second, the potential is that of a massless scalar
field, the first two lines with $E^{(k)}_s$ in place of $E^{(k)}$, with $E^{(k)}_v$ at $k=i,j$ and with
the third and fourth lines added. The $b_l$ are the eigenvalues of symmetry operators built from the
Killing tensors of the fiber.

\subsection{Singular points and boundary conditions}\label{sec:BC}

For $\lambda\ne0$ the angular equations~\eqref{SeparatedEquation}, $\mu=1,\dots,n-1$, are Fuchsian, with regular
singular points at $x_\mu=\pm\xi_k$ ($k=0,\dots,n-1$) and at infinity; for $\lambda=0$ the points
$\pm\xi_0$ are absent and infinity is an irregular singular point, as for the radial equation
below. At $x_\mu=\pm\xi_k$ the
indices are
\begin{equation}\label{IndexAxis}
 \frac{\ell_k}{2} \quad\text{and}\quad -m_k-\frac{\ell_k}{2} \,, \qquad \ell_0=\omega\xi_0 \,,
\end{equation}
with $m_0\equiv0$, the same form as for a scalar field: at $k=i,j$ the constant in $E^{(k)}_v$ cancels the
extra contribution of the double poles of the third and fourth lines of \eqref{VVPotential} (App.~\ref{sec:Indices}).
Regularity at both ends of the interval of each $x_\mu$ selects $\ell_k/2$ there and
quantizes the $b_l$, which depend on $\omega$.

The radial factor $R(r)=\Phi_n(x_n)$ obeys
\begin{equation}\label{Radial}
 \frac{d^2R}{dr^2}+\frac{F'}{F}\frac{dR}{dr}-VR=0 \,, \qquad V=V_n\big|_{x_n=-\sqrt{-1}r} \,.
\end{equation}
At a non-degenerate horizon its indices are $\pm i\rho_H$ with
\begin{equation}\label{IndexHorizon}
 \rho_H=\frac{1}{2\kappa}\bigl(\omega-\omega_{\rm SR}\bigr) \,, \qquad
 \omega_{\rm SR}=\sum_{j=1}^{n-1}n_j\Omega^{\rm H}_j \,,
\end{equation}
because only the first term of \eqref{VVPotential} has a double pole there; this is the
superradiant bound, and it is the same as for every other mode. For $\lambda\ne0$ infinity
is a regular singular point with indices $0$ and $2(|m|+n)-1$, and for $\lambda=0$ an
irregular one at which
$R\sim r^{3/2-|m|-n}\bigl(c_1H^{(1)}_\nu(\omega r)+c_2H^{(2)}_\nu(\omega r)\bigr)$, with
$\nu^2=k_\infty+(3/2-|m|-n)^2$ and $V=-\omega^2+k_\infty/r^2+\cdots$. We impose ingoing
behavior, $R\sim(r-r_h)^{-i\rho_H}$, at the horizon, and at infinity the normalizable
branch $R\sim r^{1-2(|m|+n)}$ for $\lambda<0$ or the outgoing one, $c_2=0$, for $\lambda=0$.
These conditions, with the regularity of the angular factors, determine the
quasinormal frequencies.

The radial equation serves two further problems, with other conditions
(Table~\ref{tab:BC}). The amplification factor for $\lambda=0$ (Sec.~\ref{sec:Amp}) is
computed at real $\omega$ with the ingoing condition alone: both $c_1$ and $c_2$ are present
at infinity, and the amplification is the ratio of the outgoing to the incoming wave, so that
this is not an eigenvalue problem. The onset of the superradiant instability for $\lambda<0$
(Sec.~\ref{sec:AdSOnset}) is a mode of real frequency, which is then $\omega=\omega_{\rm SR}$;
there $\rho_H=0$, the two indices at the horizon coincide, and the condition is regularity,
which excludes the logarithmic solution. All these conditions refer to a non-degenerate
horizon. At an extremal horizon, where $r_h$ is a double root of $F$, the horizon is an
irregular singular point for $\omega\ne\omega_{\rm SR}$, and the ingoing solution is fixed by
its asymptotic series there (App.~\ref{sec:MethodExtremal}); at $\omega=\omega_{\rm SR}$ it
is a regular singular point (App.~\ref{sec:ZDM}).

\begin{table}[t]
\centering\small
\begin{tabular}{lllll}
\hline
problem & $\omega$ & horizon & infinity & determines \\
\hline
quasinormal modes, $\lambda=0$ & complex & ingoing & outgoing, $c_2=0$ & $\omega$ \\
quasinormal modes, $\lambda<0$ & complex & ingoing & normalizable & $\omega$ \\
amplification, $\lambda=0$ & real & ingoing & none & $Z(\omega)$ \\
onset, $\lambda<0$ & $\omega_{\rm SR}$ & regular & normalizable & the rotation at onset \\
\hline
\end{tabular}
\caption{The conditions imposed on the radial equation~\eqref{Radial} at a
non-degenerate horizon and at infinity in the problems of Sec.~\ref{sec:Numerics}; the
angular factors are regular in every case. At $\omega=\omega_{\rm SR}$ the ingoing
solution is the regular one. The extremal horizon is described in the text.}
\label{tab:BC}
\end{table}

\section{The ten-dimensional case}\label{sec:TenD}

The smallest background with a VV mode has two groups with $m_i\ge1$, hence $n\ge3$ and
$|m|\ge2$, that is $D\ge10$; the minimum is
\begin{equation}\label{TenD}
 n=3 \,, \qquad m_1=m_2=1 \,, \qquad D=10 \,,
\end{equation}
two rotation parameters $\xi_1<\xi_2$, each taken twice, and two factors
${\mathbb C}P^1=S^2$. The metric functions are
\begin{eqnarray}\label{MetricTenD}
 X_\mu&=&-(1+\lambda x_\mu^2)(x_\mu^2-\xi_1^2)(x_\mu^2-\xi_2^2) \,, \nonumber\\
 F&=&-2Mr+(1-\lambda r^2)(r^2+\xi_1^2)^2(r^2+\xi_2^2)^2 \,,
\end{eqnarray}
with $u_1=\xi_1^2-\xi_2^2=-u_2$, $-\xi_1\le x_1\le\xi_1\le x_2\le\xi_2$, and there are two
separation constants $b_0,b_1$. There is no spectator factor, and \eqref{VVPotential}
becomes
\begin{align}\label{PotentialTenD}
 V_\mu={}&-\left(\frac{\prod_{k=1}^{2}(x_\mu^2-\xi_k^2)}{X_\mu}\right)^2
 \left(\omega+(1+\lambda x_\mu^2)\sum_{k=1}^{2}\frac{\xi_kn_k}{x_\mu^2-\xi_k^2}\right)^2
 +\frac{b_0+b_1x_\mu^2}{X_\mu} \nonumber\\
 &-\frac{x_\mu^2+2\xi_1^2}{(x_\mu^2-\xi_1^2)^2}-\frac{x_\mu^2+2\xi_2^2}{(x_\mu^2-\xi_2^2)^2}
 +\frac{2x_\mu^2+4\epsilon_1\epsilon_2\xi_1\xi_2}{(x_\mu^2-\xi_1^2)(x_\mu^2-\xi_2^2)} \nonumber\\
 &+\frac{(1+\lambda\xi_1^2)\xi_1^2u_1E^{(1)}_v}{X_\mu(x_\mu^2-\xi_1^2)}
 +\frac{(1+\lambda\xi_2^2)\xi_2^2u_2E^{(2)}_v}{X_\mu(x_\mu^2-\xi_2^2)} \nonumber\\
 &+2\,\frac{\prod_{k=1}^{2}(x_\mu^2-\xi_k^2)}{X_\mu}
 \left(\frac{\epsilon_1\xi_1}{x_\mu^2-\xi_1^2}+\frac{\epsilon_2\xi_2}{x_\mu^2-\xi_2^2}\right)
 \nonumber\\
 &\qquad\times\left(\omega+(1+\lambda x_\mu^2)\sum_{k=1}^{2}\frac{\xi_kn_k}{x_\mu^2-\xi_k^2}\right) \,,
\end{align}
for $\mu=1,2$ and, with $X_3=-F/((r^2+\xi_1^2)(r^2+\xi_2^2))$ and $x_3=-\sqrt{-1}\,r$, for the
radial direction.

On $S^2$ the gauged vector harmonics are completely explicit~\cite{Weinberg}: they exist for
\begin{equation}\label{TenDQuantumNumbers}
 |Q_i|=\ell_i+1\ge2 \,, \qquad \epsilon_i={\rm sgn}(Q_i) \,, \qquad \ell_i=1,2,\dots \,,
\end{equation}
one value of $\ell_i$ for each admissible $Q_i=-n_i$, with multiplicity $\ell_i$, and
eigenvalue $E^{(i)}_v=2(\ell_i-1)$. The tower
\eqref{VectorHarmonic}, which holds for $m_i\ge2$, does not give this spectrum by itself: on
${\mathbb C}P^1$ the transverse vector harmonics of pure type are the holomorphic sections of
a line bundle of degree $|Q_i|-2$, so only its lowest level $k=0$, with
$\epsilon_i={\rm sgn}(Q_i)$, survives, and there \eqref{VectorHarmonic} agrees with
$2(\ell_i-1)$. The lowest modes, which we study below,
have $\ell_1=\ell_2=1$, $|n_1|=|n_2|=2$ and $E^{(1)}_v=E^{(2)}_v=0$: the co-rotating mode
$(n_1,n_2)=(2,2)$ and the counter-rotating mode $(2,-2)$, with $\epsilon_i=-{\rm sgn}(n_i)$.
We label the modes by
\begin{equation}\label{TotalDegree}
 L\equiv\ell_1+\ell_2=|Q_1|+|Q_2|-2 \,.
\end{equation}
At $\xi_1=\xi_2=0$ the mode becomes a gravitational perturbation of the
Schwarzschild-Tangherlini black hole, and $L$ is its angular degree on $S^8$; the lowest
modes have $L=2$.
For $\lambda\ne0$ the angular equation has seven regular singular points,
\begin{equation}\label{RiemannTenD}
 \Phi_\mu=P\left\{
 \begin{array}{cccc}
 \pm\xi_0 & \pm\xi_1 & \pm\xi_2 & \infty \\
 \ell_0/2 & \ell_1/2 & \ell_2/2 & 0 \\
 -\ell_0/2 & -1-\ell_1/2 & -1-\ell_2/2 & 9
 \end{array}
 \; ; \; x_\mu\right\} \,, \qquad \ell_0=\omega\xi_0 \,,
\end{equation}
and the superradiant bound \eqref{IndexHorizon} is $\omega_{\rm SR}=2(\Omega^{\rm H}_1\pm\Omega^{\rm H}_2)$
for $(2,\pm2)$.

\section{Numerical results}\label{sec:Numerics}

\subsection{Setting}\label{sec:Setting}

We solve the separated equations of Sec.~\ref{sec:TenD} for the lowest co-rotating mode
$(n_1,n_2)=(2,2)$ and counter-rotating mode $(2,-2)$, each on two families of backgrounds
with a fixed ratio of the rotation parameters, $b/a\equiv\xi_2/\xi_1=1.15$ or $2$: four cases in all.
The angular momentum in a plane of rotation with parameter $\xi_i$ is
$J_i\propto M\xi_i/\bigl((1+\lambda\xi_i^2)\prod_{j=1}^{n-1}(1+\lambda\xi_j^2)^{m_j+1}\bigr)$, with
a factor of proportionality common to all planes~\cite{GPP}. For $\lambda=0$ it is proportional
to the rotation parameter, and each family is that of a fixed ratio $J_2/J_1=b/a$ of the angular
momenta in the planes of $\xi_2$ and $\xi_1$. For $\lambda<0$ the ratio is
$J_2/J_1=(b/a)(1+\lambda\xi_1^2)/(1+\lambda\xi_2^2)$, which tends to $b/a$ for small BHs
but grows along a family of fixed $b/a$ as $\xi_2$ approaches $\xi_0$.

For $\lambda=0$
we set $M=1$, which measures lengths in units of
$M^{1/(D-3)}$ with $D=10$. We measure the rotation by
$q=\Omega^{\rm H}_2/\Omega^{\rm H}_{2,\rm ext}$, where $\Omega^{\rm H}_2$ is the horizon
angular velocity in the plane of the larger rotation parameter $\xi_2$, and
$\Omega^{\rm H}_{2,\rm ext}$ is its value for the extremal BH with the same $b/a$.
$q$ thus serves as an extremality parameter, running from $0$ (Schwarzschild-Tangherlini) to $1$ (extremal). The extremal BHs have
$\xi_1=0.82964$, $r_h=0.33504$ ($b/a=1.15$) and $\xi_1=0.62058$, $r_h=0.30391$ ($b/a=2$).

For $\lambda<0$, we measure lengths instead in units of the anti-de Sitter radius by setting $\xi_0=1$
($\lambda=-1$). $M$ is then a free parameter, and we label the BHs by their areal radius
$r_A$ and mean horizon angular velocity $\bar\Omega$ (Sec.~\ref{sec:AdSOnset}).

The angular equations are solved for $(b_0,b_1)$ by imposing the regular
indices at both ends of each interval. Throughout, we take the node-free solution of the
angular equations, continued in $\omega$ from its value at $\omega=0$; modes with nodes in the
polar directions are not considered, and our statements on stability refer to the node-free
sector only. The radial equation is integrated from a Frobenius
series of the ingoing solution at the horizon and matched to the boundary condition at
infinity that the problem requires (Table~\ref{tab:BC}). The method and its checks are described in App.~\ref{sec:Method}; the
quasinormal frequencies of the modes followed from $q=0$, the amplification factors and the
onsets are converged to a relative accuracy better than $10^{-6}$, with a few
exceptions stated in App.~\ref{sec:MethodChecks}.

\subsection{Quasinormal modes for \texorpdfstring{$\lambda=0$}{lambda=0}}

\subsubsection{Fundamental modes}\label{sec:QNMFundamental}

\begin{figure}[htbp]
\centering
\includegraphics[width=\textwidth]{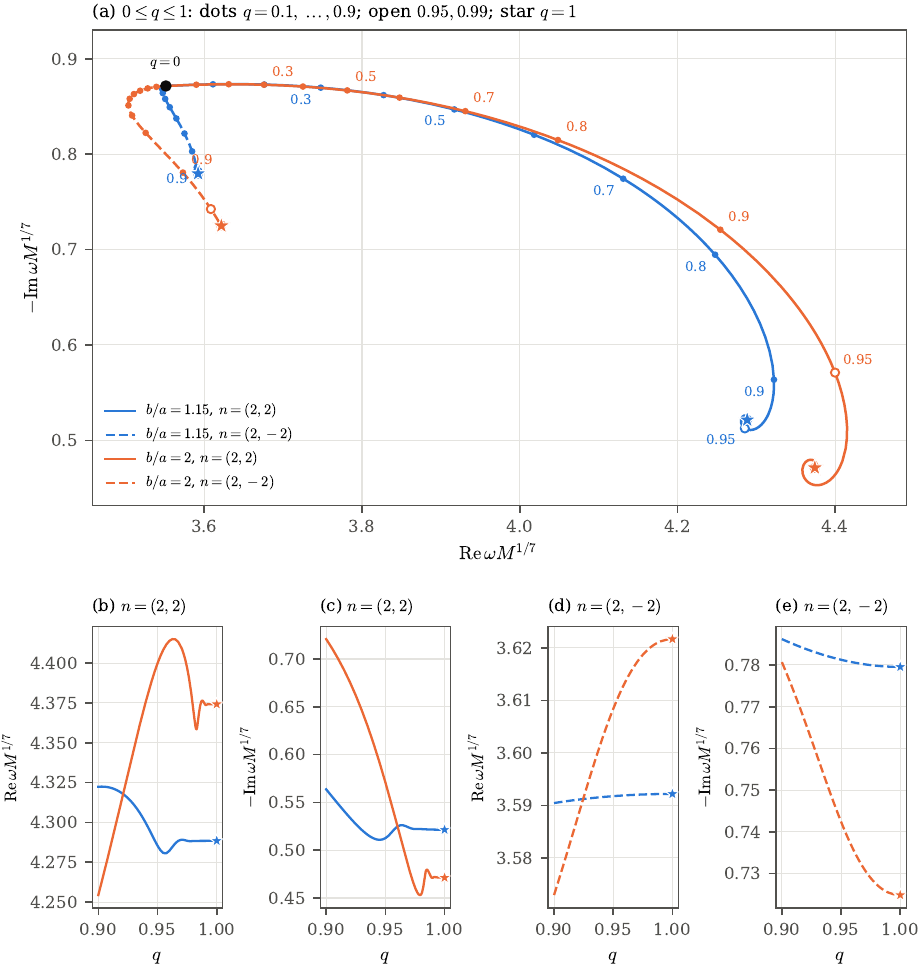}
\caption{The fundamental VV quasinormal frequency for $\lambda=0$ ($M=1$), for $b/a=1.15$
(blue) and $2$ (orange), $(n_1,n_2)=(2,2)$ (solid) and $(2,-2)$ (dashed). (a) The path in the
complex $\omega$-plane for $0\le q\le1$, $q=\Omega^{\rm H}_2/\Omega^{\rm H}_{2,\rm ext}$; all four
paths start from the Schwarzschild-Tangherlini mode at $q=0$ (black dot), and stars mark
the exactly extremal BHs. (b)--(e) ${\rm Re}\,\omega$ and $-{\rm Im}\,\omega$ against $q$ for
$q\ge0.9$. As $q\to1$ the $(2,2)$ frequencies approach their extremal values with an
oscillation of decreasing amplitude, the $(2,-2)$ frequencies monotonically. ${\rm Im}\,\omega$ stays negative up to and including
extremality.}
\label{fig:QNM}
\end{figure}

Figure~\ref{fig:QNM} and Table~\ref{tab:QNM} show the fundamental quasinormal mode of each
family\footnote{By the fundamental mode we mean the mode continued from the fundamental
mode of the non-rotating BH; near extremality it need not be the least damped one.}, continued from the $L=2$ mode $\omega=3.5513-0.8714i$ of the ten-dimensional
Schwarzschild-Tangherlini black hole at $q=0$, into which our modes go over as the
rotation is switched off ($L=\ell_1+\ell_2$ is the angular degree on $S^8$,
\eqref{TotalDegree}). In all four cases ${\rm Im}\,\omega<0$ for
every $q$, including the exactly extremal BH, $q=1$, which we compute with a formulation
adapted to the degenerate horizon. The damping rate of these modes does not vanish at extremality: at $q=1$,
$-{\rm Im}\,\omega$ lies between $0.47$ and $0.78$
(Table~\ref{tab:QNM}). Near extremality the
co-rotating modes $(2,2)$ wind around in the $\omega$-plane, with an amplitude that decreases
rapidly as $q\to1$; the counter-rotating modes $(2,-2)$ approach their extremal values
monotonically.

\begin{table}[htbp]
\centering
\resizebox{\textwidth}{!}{\begin{tabular}{ccccccc}
\hline
$b/a$ & $(n_1,n_2)$ & $q=0.5$ & $0.9$ & $0.99$ & $0.999$ & $1$ \\
\hline
$1.15$ & $(2,2)$ & $3.917029-0.846850i$ & $4.322350-0.563635i$ & $4.288420-0.521572i$ & $4.288437-0.521408i$ & $4.288438-0.521406i$ \\
$1.15$ & $(2,-2)$ & $3.556199-0.849205i$ & $3.590451-0.786198i$ & $3.592172-0.779605i$ & $3.592189-0.779536i$ & $3.592189-0.779536i$ \\
$2$ & $(2,2)$ & $3.781309-0.866775i$ & $4.254391-0.720786i$ & $4.374024-0.471170i$ & $4.374167-0.471262i$ & $4.374168-0.471254i$ \\
$2$ & $(2,-2)$ & $3.505423-0.858023i$ & $3.572923-0.780684i$ & $3.621247-0.725450i$ & $3.621677-0.724853i$ & $3.621681-0.724848i$ \\
\hline
\end{tabular}}
\caption{The fundamental VV quasinormal frequency $\omega M^{1/7}$ for $\lambda=0$. The column
$q=1$ is the exactly extremal BH.}
\label{tab:QNM}
\end{table}

\subsubsection{Zero-damped modes}\label{sec:QNMZeroDamped}

The fundamental mode is not, however, the least damped mode of a nearly extremal BH.
In each case there is also a tower of so-called zero-damped modes, like those of the Kerr black hole~%
\cite{Detweiler1980,Hod,YangEtAl,YangEtAl2}.\footnote{As $q\to1$ the region near the horizon
becomes a long throat. A wave trapped in it co-rotates with the horizon, which draws its
frequency to $\omega_{\rm SR}$, and the redshift in the throat stretches its time scale to
order $1/\kappa$, which sets its damping rate. In the Kerr black hole, likewise, the
co-rotating modes approach $\omega=m\Omega_H$ as $a\to M$; for some $(\ell,m)$ they coexist
with modes whose damping stays finite, as the fundamental mode does here.} These modes have the same (azimuthal and angular) quantum numbers as the
fundamental mode. As the BH approaches extremality, their frequencies tend
to the superradiant bound $\omega_{\rm SR}$, and their damping rates go to zero in
proportion to the surface gravity $\kappa$:
\begin{equation}\label{ZDMTower}
 \omega\simeq\omega_{\rm SR}+\kappa\bigl(\eta_h-i(N+\Delta_+)\bigr) \,, \qquad N=0,1,2,\dots \,.
\end{equation}
Here $N$ is the radial overtone number within the tower.
The real constants $\eta_h$ and $\Delta_+$ depend only on the near-horizon geometry of
the extremal BH and are given in App.~\ref{sec:ZDM}. The lowest of these modes,
$N=0$, has $-{\rm Im}\,\omega\simeq\Delta_+\kappa$. It becomes the least damped mode for
$q\gtrsim0.96$ when $b/a=1.15$, and for $q\gtrsim0.98$ when $b/a=2$.

\subsubsection{Modulation of the fundamental modes}\label{sec:QNMModulation}

As this tower moves up toward the real
axis it passes the fundamental mode, and the wiggles of Fig.~\ref{fig:QNM} suggest that
each passage modulates it. In App.~\ref{sec:ModulationLaw} we give a heuristic argument for such a modulation.
According to this argument,
the frequency $\omega$ of the fundamental mode is shifted by
\begin{equation}\label{ModulationLaw}
 \delta\omega\mathrel{\simeq}\mathcal{C}\,e^{-2\pi(\omega-\omega_*)/\kappa} \,, \qquad
 \omega_*=\omega_{\rm SR}+\eta_h\kappa \,,
\end{equation}
with a constant $\mathcal{C}$ that the argument does not fix. Since $\omega_*$ is real,
the shift has the modulus $|\mathcal{C}|\,e^{-2\pi d/\kappa}$, with
$d={\rm Re}\,(\omega-\omega_*)$, and the phase $-2\pi\,{\rm Im}\,\omega/\kappa$ (up to a
constant). As $q\to1$, $\kappa\to0$ while ${\rm Im}\,\omega$ stays finite, so $\delta\omega$
oscillates ever faster, with an amplitude that decreases as $e^{-2\pi d/\kappa}$. The law would thus explain why only the co-rotating modes
wiggle: for them $d$ is small and the wiggles are visible, while for the counter-rotating modes $\omega_{\rm SR}$ is far below
${\rm Re}\,\omega$ and the amplitude is below $10^{-16}$. The numerical modulation of
the co-rotating modes agrees with the law \eqref{ModulationLaw}
(App.~\ref{sec:ModulationLaw}), and we find the same behavior for the Kerr black hole
(App.~\ref{sec:ModulationKerr}).
A rigorous derivation of the law, and of $\mathcal{C}$, is left open.

\subsection{Superradiant amplification for \texorpdfstring{$\lambda=0$}{lambda=0}}\label{sec:Amp}

\begin{figure}[htbp]
\centering
\includegraphics[width=0.49\textwidth]{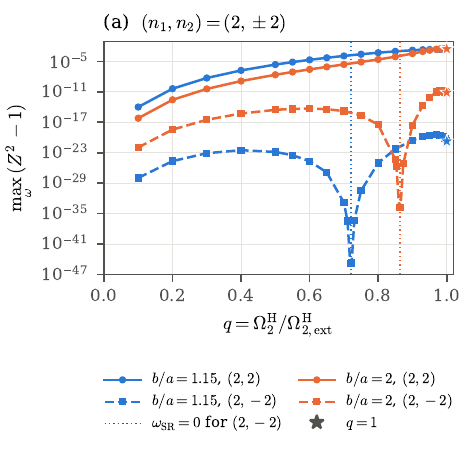}\hfill
\includegraphics[width=0.49\textwidth]{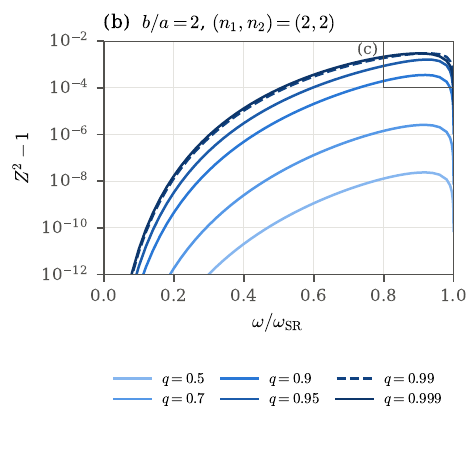}\\[1ex]
\includegraphics[width=0.49\textwidth]{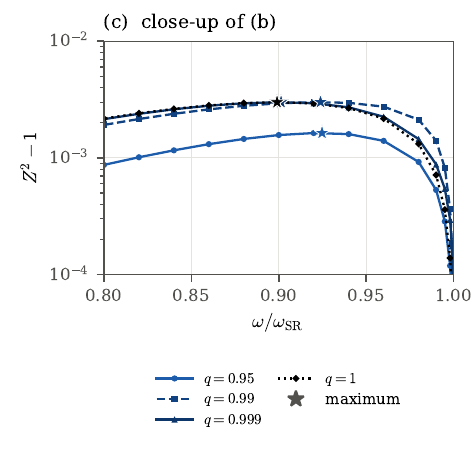}
\caption{(a) The maximum superradiant amplification $\max_\omega(Z^2-1)$ against $q$, with the
line styles of Fig.~\ref{fig:QNM}; the stars are the extremal BH, $q=1$. The $(2,-2)$ amplification is below
$2\times10^{-11}$ for all $q$ and vanishes where $\omega_{\rm SR}=2(\Omega^{\rm
H}_1-\Omega^{\rm H}_2)$ changes sign (dotted lines); to the left of them (at smaller $q$) the dashed curves show the
conjugate mode $(-2,2)$. (b) $Z^2-1$ against $\omega/\omega_{\rm SR}$ for $b/a=2$,
$(n_1,n_2)=(2,2)$ at several $q$. (c) The boxed region of (b) for $q=0.95$, $0.99$,
$0.999$ and $1$: the computed points, joined by straight lines, and the maximum over $\omega$
(stars). Close to extremality the curves change little; the maximum moves slightly to smaller
$\omega/\omega_{\rm SR}$, so that the curves for $q=0.99$ and $0.999$ cross; those for
$q=0.999$ and $1$ nearly coincide.}
\label{fig:Amp}
\end{figure}

The amplification factor $Z=|A_{\rm out}/A_{\rm in}|$ is the ratio of the amplitudes of the
outgoing and the incoming waves at infinity for a wave of real frequency that is
ingoing at the horizon (Table~\ref{tab:BC}), so that the energy
is amplified by $Z^2-1$; superradiance, $Z>1$, occurs for
$0<\omega<\omega_{\rm SR}$. Figure~\ref{fig:Amp} and Table~\ref{tab:Amp} show its maximum over
$\omega$, up to and including the extremal BH, $q=1$.

For the co-rotating mode the maximum grows with $q$ and saturates near extremality at
$2.45\times10^{-3}$ ($b/a=1.15$) and $3.00\times10^{-3}$ ($b/a=2$). On the same BHs the
ten-dimensional tensor modes $(n_1,n_2)=(4,0)$, $(0,4)$ have maxima between $4.4\times10^{-4}$ and
$3.5\times10^{-3}$ at $q=1$~\cite{Fpaper}, except $(4,0)$ at $b/a=2$, whose $\omega_{\rm SR}$ is the largest:
its maximum inside the window is $2.3\times10^{-2}$, and the extremal BH, at which this mode
has $\gamma_h=0.277>1/4$, so that the effective Breitenlohner-Freedman bound of the near-horizon
throat is violated (App.~\ref{sec:ZDM}), amplifies it by up to $5.7\times10^{-2}$ as
$\omega\to\omega_{\rm SR}$. The amplification is thus set mainly by $\omega_{\rm SR}$
rather than by the type of perturbation. The maximum is
reached slightly before extremality, at $q\simeq0.98$ ($b/a=1.15$) and $0.99$ ($b/a=2$), and
exceeds its value at $q=1$ by $0.01\%$ and $0.3\%$ (Fig.~\ref{fig:Amp}(c)).\footnote{\label{fn:KerrAmp}A
maximum below extremality is not peculiar to the VV mode: on the Kerr black hole the
largest amplification of the $\ell=m=1$ mode is reached at $a/M\simeq0.987$ for a massless scalar
field~\cite{SiqueiraRichartz} and at $a/M\simeq0.9976$ for the electromagnetic field, while that
of the gravitational $\ell=m=2$ mode increases up to extremality
(App.~\ref{sec:MethodKerr}). On the singly spinning Myers-Perry black holes
in five to seven dimensions, too, the largest amplification of the $\ell=m=1$ mode of
a massless scalar field is
reached at a finite spin, in five dimensions below extremality~\cite{BritoMSc}.}

For the counter-rotating mode
the bound $\omega_{\rm SR}=2(\Omega^{\rm H}_1-\Omega^{\rm H}_2)$ changes sign at
$q=0.7205$ ($b/a=1.15$) and $0.8632$ ($b/a=2$), where the amplification vanishes. Below
this point the superradiant window of $(2,-2)$ lies at negative frequencies,
$\omega_{\rm SR}<\omega<0$; by the conjugation of Sec.~\ref{sec:VV} it is the window
$0<\omega<2(\Omega^{\rm H}_2-\Omega^{\rm H}_1)$ of the mode $(-2,2)$, whose amplification is shown in Fig.~\ref{fig:Amp} and Table~\ref{tab:Amp}
for these $q$.
As a function of $q$ the maximum therefore drops to zero once and has two humps; it never
exceeds $2\times10^{-11}$.

\begin{table}[htbp]
\centering
\resizebox{\textwidth}{!}{\begin{tabular}{cclllllll}
\hline
$b/a$ & $(n_1,n_2)$ & \multicolumn{1}{c}{$q=0.5$} & \multicolumn{1}{c}{$0.7$} & \multicolumn{1}{c}{$0.9$} & \multicolumn{1}{c}{$0.95$} & \multicolumn{1}{c}{$0.99$} & \multicolumn{1}{c}{$0.999$} & \multicolumn{1}{c}{$1$} \\
\hline
$1.15$ & $(2,2)$ & $2.428\times10^{-6}$ & $1.234\times10^{-4}$ & $1.630\times10^{-3}$ & $2.312\times10^{-3}$ & $2.449\times10^{-3}$ & $2.449\times10^{-3}$ & $2.449\times10^{-3}$ \\
$1.15$ & $(2,-2)$ & $1.469\times10^{-23}$ & $1.494\times10^{-33}$ & $2.886\times10^{-21}$ & $2.707\times10^{-20}$ & $1.430\times10^{-20}$ & $1.971\times10^{-21}$ & $1.857\times10^{-21}$ \\
$2$ & $(2,2)$ & $2.376\times10^{-8}$ & $2.594\times10^{-6}$ & $3.566\times10^{-4}$ & $1.634\times10^{-3}$ & $3.004\times10^{-3}$ & $2.995\times10^{-3}$ & $2.995\times10^{-3}$ \\
$2$ & $(2,-2)$ & $2.906\times10^{-15}$ & $1.648\times10^{-15}$ & $2.705\times10^{-18}$ & $8.978\times10^{-13}$ & $1.413\times10^{-11}$ & $7.616\times10^{-12}$ & $7.556\times10^{-12}$ \\
\hline
\end{tabular}}
\caption{$\max_\omega(Z^2-1)$ for $\lambda=0$; $q=1$ is the exactly extremal BH. For $(2,-2)$ below the sign change of
$\omega_{\rm SR}$ ($q=0.5$ and $0.7$) the value is that of the conjugate mode $(-2,2)$.}
\label{tab:Amp}
\end{table}

\subsection{Higher modes for \texorpdfstring{$\lambda=0$}{lambda=0}}\label{sec:HigherModes}

The modes $(2,\pm2)$ have $E^{(1)}_v=E^{(2)}_v=0$ (see Sec.~\ref{sec:TenD}), so the terms of \eqref{PotentialTenD}
proportional to $E^{(i)}_v$ drop out. On ${\mathbb C}P^1$ the eigenvalue is fixed by the
charge, $E^{(i)}_v=2(|n_i|-2)$ by \eqref{TenDQuantumNumbers}; hence the modes with
$E^{(i)}_v\neq0$ are those with $|n_i|\ge3$, for which $L=|n_1|+|n_2|-2$ of \eqref{TotalDegree} and $\omega_{\rm SR}$ of \eqref{IndexHorizon} change as
well.

To examine the properties of modes with $E^{(i)}_v\neq 0$,
we have repeated the computations of the two preceding subsections for
$(n_1,n_2)=(3,\pm3)$, $(4,4)$, $(2,3)$ and $(3,2)$ (Table~\ref{tab:Excited}). They
behave as $(2,\pm2)$ do. The fundamental mode, continued from the Schwarzschild-Tangherlini
mode of the same $L$, is damped for every $q$ up to and including $q=1$; the co-rotating
modes are modulated near extremality and the counter-rotating ones approach their limits
monotonically. The damping rate of the extremal BH decreases with $L$ for the co-rotating
modes ($-{\rm Im}\,\omega=0.47$, $0.45$ and $0.32$, $0.30$, $0.16$ for $(2,2)$, $(2,3)$ and $(3,2)$,
$(3,3)$, $(4,4)$, $b/a=2$); that of the
counter-rotating modes stays near $0.73$. The
amplification of the co-rotating modes saturates near extremality at $(1.8$--$2.8)\times10^{-3}$, below that of $(2,2)$ and decreasing with $L$;
that of the counter-rotating modes is smaller still.

\begin{table}[htbp]
\centering
\small
\resizebox{\textwidth}{!}{\begin{tabular}{ccccccc}
\hline
 & & & \multicolumn{2}{c}{$b/a=1.15$} & \multicolumn{2}{c}{$b/a=2$} \\
$(n_1,n_2)$ & $(E^{(1)}_v,E^{(2)}_v)$ & $L$ & $\omega$, $q=1$ & $\max_\omega(Z^2-1)$ & $\omega$, $q=1$ & $\max_\omega(Z^2-1)$ \\
\hline
$(2,2)$ & $(0,0)$ & $2$ & $4.2884-0.5214i$ & $2.449\times10^{-3}$ & $4.3742-0.4713i$ & $2.995\times10^{-3}$ \\
$(2,-2)$ & $(0,0)$ & $2$ & $3.5922-0.7795i$ & $1.857\times10^{-21}$ & $3.6217-0.7248i$ & $7.556\times10^{-12}$ \\
$(3,3)$ & $(2,2)$ & $4$ & $6.0873-0.3757i$ & $2.085\times10^{-3}$ & $6.2678-0.3003i$ & $2.609\times10^{-3}$ \\
$(3,-3)$ & $(2,2)$ & $4$ & $4.8404-0.7860i$ & $4.455\times10^{-27}$ & $4.8786-0.7322i$ & $2.255\times10^{-14}$ \\
$(4,4)$ & $(4,4)$ & $6$ & $7.9453-0.2493i$ & $1.767\times10^{-3}$ & $8.2415-0.1633i$ & $2.250\times10^{-3}$ \\
$(2,3)$ & $(0,2)$ & $3$ & $5.1460-0.4588i$ & $2.264\times10^{-3}$ & $5.1181-0.4475i$ & $2.753\times10^{-3}$ \\
$(3,2)$ & $(2,0)$ & $3$ & $5.2140-0.4338i$ & $2.267\times10^{-3}$ & $5.5156-0.3185i$ & $2.834\times10^{-3}$ \\
\hline
\end{tabular}}
\caption{The fundamental quasinormal frequency of the exactly extremal BH
($\lambda=0$, $M=1$) and the maximum amplification of the same BH for modes with $E^{(i)}_v\neq0$, beside $(2,\pm2)$ (whose amplification is
repeated from Table~\ref{tab:Amp}). For $b/a=2$ the co-rotating modes $(3,3)$, $(4,4)$ and
$(3,2)$ are still modulated near $q=1$ (their values at $q=0.995$ differ from these by up to
$0.05$).}
\label{tab:Excited}
\end{table}

\subsection{Superradiant instability for \texorpdfstring{$\lambda=-1$}{lambda=-1}}\label{sec:AdSOnset}

We now ask which black holes are unstable for $\lambda=-1$. For a slowly rotating black hole every
quasinormal frequency has ${\rm Im}\,\omega<0$; as the rotation grows, the instability sets
in where one of them crosses the real axis. The onset is therefore marked by a mode of real
frequency, a solution of \eqref{Radial} with real $\omega$ that is regular at the horizon
and normalizable at infinity.

In anti-de Sitter space the frequency of such a mode is fixed. For real $\omega$ the flux
$F\,{\rm Im}(\bar R\,dR/dr)$ of a solution is independent of $r$. For the mode it vanishes
at infinity, where the solution is normalizable, while at the horizon it is proportional to
$\omega-\omega_{\rm SR}$ by \eqref{IndexHorizon}; hence $\omega=\omega_{\rm SR}$~\cite{KLR}.
The instability thus sets in where $\omega_{\rm SR}$ is itself a quasinormal frequency.
To find the onset we set $\omega=\omega_{\rm SR}$ and vary the rotation of the black hole at fixed size
(below) until the solution regular at the horizon and the one normalizable at infinity
become proportional, i.e.\ until their Wronskian vanishes. As the rotation grows beyond the
onset, ${\rm Re}\,\omega$ of the mode falls into the range
$0<{\rm Re}\,\omega<\omega_{\rm SR}$. The mode is then superradiant, the flux it sends out
is reflected back by the boundary, and it grows~\cite{KLR}.

\subsubsection{Co-rotating modes}\label{sec:OnsetCoRotating}

We follow the co-rotating modes $n_1=n_2\equiv\bar n$, $\ell_1=\ell_2=\bar n-1$, for $\bar n=2,\dots,9$, the
lowest of which is $(n_1,n_2)=(2,2)$, and measure the size of the BH by its areal radius
$r_A$, $r_A^{8}=\prod_{i=1}^{4}(r_h^2+a_i^2)/(1-a_i^2)$ with
$(a_1,\dots,a_4)=(\xi_1,\xi_1,\xi_2,\xi_2)$ ($\xi_0=1$), and its rotation by the mean angular
velocity $\bar\Omega=(\Omega^{\rm H}_1+\Omega^{\rm H}_2)/2$, so that $\omega_{\rm SR}=2\bar n\bar\Omega$.
Figure~\ref{fig:Onset} shows the onset curves: a mode is unstable above its curve.
For a small BH the onset tends to the lowest normal mode of anti-de Sitter
space, $\omega_{\rm SR}\xi_0=L+D-1=L+9$ with $L=2\bar n-2$ by \eqref{TotalDegree}
(App.~\ref{sec:LargeQSmall}). Each
curve therefore starts at the small-BH threshold $\bar\Omega\xi_0=(2\bar n+7)/(2\bar n)$, stays almost flat
(it drops by at most $1.3\%$) and, for the modes shown, ends on the curve of
extremal BHs (Table~\ref{tab:Onset}).\footnote{\label{fn:NoEnd}This need not be so for higher
modes: on the extremal curve $\bar\Omega\xi_0$ decreases only to $1.059$ ($b/a=1.15$) and
$1.369$ ($b/a=2$) as $r_A\to\infty$ (see below), and the thresholds with $\bar n\ge60$
($b/a=1.15$) and $\bar n\ge10$ ($b/a=2$) lie below these values, so that the curves of these
modes need not meet the extremal curve at all. For $b/a=2$ the computed onsets
of $\bar n=12$ to $20$ lie below the extremal curve at every size we computed ($r_A=0.3$, $1$
and $2$; App.~\ref{sec:LargeQFinite}).}
For the lowest mode,
$\bar n=2$, the unstable BHs are therefore, to good accuracy, those with
$\bar\Omega\xi_0>2.75$, and its curve ends at the extremal BH with $r_A=0.367$
($b/a=1.15$) or $0.388$ ($b/a=2$).

We summarize how the ratio $b/a$ affects the onset of this mode
in Fig.~\ref{fig:OnsetRatio}. At equal $r_A$ the two values of $\bar\Omega\xi_0$ differ by
less than $10^{-6}$ up to $r_A=0.2$, as expected for small BHs, whose onset tends to the
normal mode $L+9$ whatever the ratio.
Near the extremal end of $b/a=1.15$ the two curves differ more visibly, and the BH with
$b/a=1.15$ becomes unstable at a slightly smaller $\bar\Omega\xi_0$ at equal $r_A$: at its extremal end,
$r_A=0.367$, $\bar\Omega\xi_0=2.7440$, against $2.7449$ for $b/a=2$. The BH with $b/a=2$, however, becomes extremal only at a larger size,
$r_A=0.388$, and its curve ends lower, at $\bar\Omega\xi_0=2.7410$. Compared at the extremal
ends, it is the BH with $b/a=2$ that becomes unstable at the smaller $\bar\Omega\xi_0$.

At any fixed size the onset of a co-rotating mode of large $\bar n$ approaches the
normal mode $\omega_{\rm SR}\xi_0=L+9$ (see the argument in App.~\ref{sec:LargeQFinite}), so that the threshold
$\bar\Omega\xi_0=(2\bar n+7)/(2\bar n)$ tends to $1$: every BH with $\bar\Omega\xi_0>1$ is
unstable to sufficiently high modes. On the extremal curve $\bar\Omega\xi_0$ decreases as
$r_A$ grows, and as $r_A\to\infty$ ($\xi_2\to\xi_0$) it tends to $1.059$ for $b/a=1.15$ and
to $1.369$ for $b/a=2$. Every nearly extremal BH therefore lies above $1$ and is unstable
to sufficiently high modes, with growth rates expected to be exponentially small in $\bar n$~%
\cite{KLR}.

\subsubsection{Counter-rotating modes}\label{sec:OnsetCounter}

Counter-rotating modes ($n_1n_2<0$) also become unstable, but they are less
unstable than their co-rotating counterparts $(|n_1|,|n_2|)$.
The two modes have the same
$L=|n_1|+|n_2|-2$, so that both onsets lie at $|\omega_{\rm SR}|\xi_0\approx L+9$
(App.~\ref{sec:LargeQ}).
The superradiant bound \eqref{IndexHorizon} of the
counter-rotating mode, $|\omega_{\rm SR}|=\bigl||n_1|\Omega^{\rm H}_1-|n_2|\Omega^{\rm H}_2\bigr|$,
is however smaller than that of its counterpart, $|n_1|\Omega^{\rm H}_1+|n_2|\Omega^{\rm H}_2$,
so that at fixed $r_A$ the counter-rotating mode reaches its onset only at a faster rotation.
For $(\bar n,-\bar n)$ the onset condition is $\tfrac12|\Omega^{\rm H}_1-\Omega^{\rm H}_2|\xi_0>1+7/(2\bar n)$:
whereas the co-rotating mode needs the mean angular velocity to exceed this value, the
counter-rotating one needs half the difference of the two angular velocities to exceed it.
For the lowest of them, $(2,-2)$, this is $|\Omega^{\rm H}_1-\Omega^{\rm H}_2|\xi_0>5.5$, met only
for $r_A<0.0928$ ($b/a=2$) or $0.0179$ ($b/a=1.15$), far below the radii $0.388$ and $0.367$
up to which $(2,2)$ is unstable.

For general azimuthal numbers the onset of a small BH still tends to
$|\omega_{\rm SR}|\xi_0=L+9$ (App.~\ref{sec:LargeQSmall}), and we expect it to do so at any
fixed size as $L$ grows (App.~\ref{sec:LargeQFinite}). The condition for instability is then
$|n_1\Omega^{\rm H}_1+n_2\Omega^{\rm H}_2|\xi_0>|n_1|+|n_2|+7$, up to a correction that vanishes
as $L\to\infty$, and, as one of them grows with the other fixed, it tends to
$\Omega^{\rm H}_i\xi_0>1$. At any fixed size the sector of the VV modes is thus unstable beyond the bound of Hawking and Reall, $\max_i\Omega^{\rm H}_i\xi_0=1$~\cite{HawkingReall}.

\subsubsection{Higher radial overtones}\label{sec:OnsetOvertones}

So far we have considered
the onset of the instability of the lowest radial overtone for each angular mode (with fixed $(n_1,n_2)$ and $\ell_i$).
We now summarize how the higher radial overtones of the same angular mode behave. As the
rotation grows further at fixed $r_A$, they become unstable one after another, each at an
onset of its own.
For a small BH,
an overtone reaches its onset as $\omega_{\rm SR}$ increases past a normal mode of anti-de Sitter space.

In a nearly extremal BH some overtones can also reach their onsets in another way.
The region near the horizon of such a BH is a throat whose geometry contains
two-dimensional anti-de Sitter space, and whose extent in $\ln(r-r_h)$ grows as
$\ln(1/\epsilon)$, $\epsilon=(r_h-r_-)/r_h$, with $r_-$ the next root of $F$ below $r_h$.
At $\omega=\omega_{\rm SR}$ the radial equation there is that of a static charged scalar
field on this space~\cite{DurkeeReall,DiasSantosStein}, and for $\epsilon r_h\ll r-r_h\ll r_h$ its solutions behave as
$(r-r_h)^{-\Delta_\pm}$, $\Delta_\pm=\tfrac12\pm\sqrt{\tfrac14-\gamma_h}$, with the exponent $\gamma_h$ of the extremal BH
(App.~\ref{sec:ZDM}).

If $\gamma_h>1/4$, so that the effective Breitenlohner-Freedman (BF) bound~\cite{DurkeeReall} is
violated, the solution oscillates in $\ln(r-r_h)$ across the throat, and as the throat
lengthens further overtones reach their onsets, which accumulate at extremality. If
$\gamma_h<1/4$ it does not oscillate, and the lengthening of the throat brings no further
onset. The lowest modes $(2,\pm2)$ satisfy the bound at every size of the BH, and, at the sizes we scanned, we find
no onset near extremality down to $\epsilon=10^{-9}$.
 Higher co-rotating modes can violate it, and then their unstable overtones
accumulate as the BH approaches extremality (App.~\ref{sec:LargeQThroat}).

\begin{figure}[htbp]
\centering
\includegraphics[width=\textwidth]{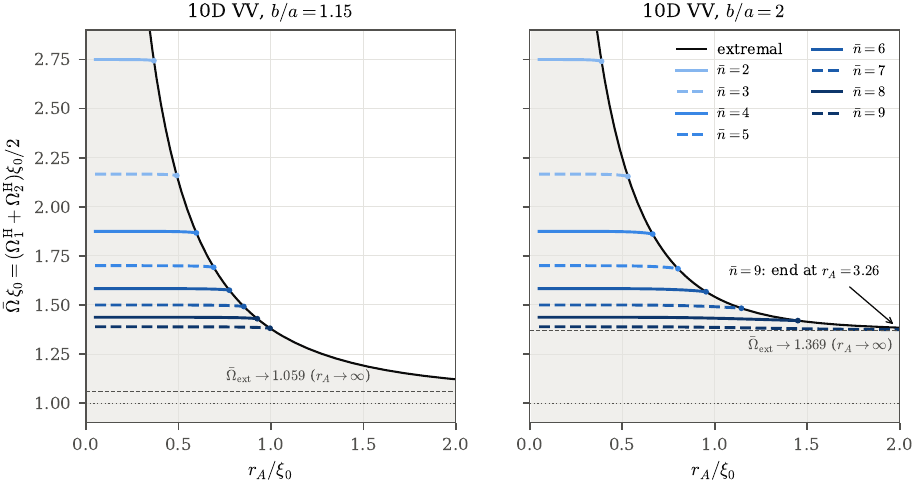}
\caption{Onset of the superradiant instability of the co-rotating VV modes
$(n_1,n_2)=(\bar n,\bar n)$, $\ell_i=\bar n-1$, $\bar n=2,\dots,9$, for $\lambda=-1$ ($\xi_0=1$), against the areal
radius $r_A$, for $b/a=1.15$ (left) and $2$ (right). Shaded: black holes; its upper
boundary is the extremal curve, along which $\bar\Omega\xi_0$ decreases to
$1.059$ (left) and $1.369$ (right) (thin black dashed lines) as $\xi_2\to\xi_0$, where $r_A\to\infty$.
Dotted: $\bar\Omega\xi_0=1$, the limit of the thresholds as $\bar n\to\infty$.
Each mode is unstable above its curve; the curve is computed up to its end on the
extremal curve (dots; Table~\ref{tab:Onset}), which for $b/a=2$, $\bar n=9$ lies outside the
frame, at $r_A=3.26$.}
\label{fig:Onset}
\end{figure}

\begin{figure}[htbp]
\centering
\includegraphics[width=0.49\textwidth]{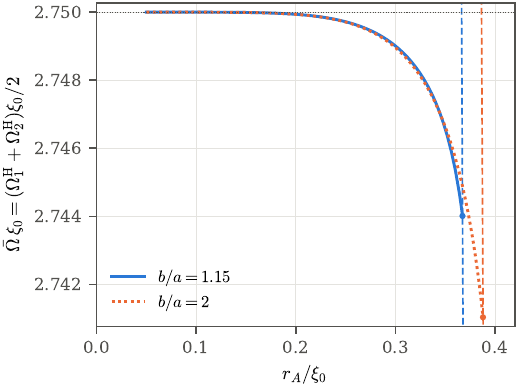}\hfill
\includegraphics[width=0.49\textwidth]{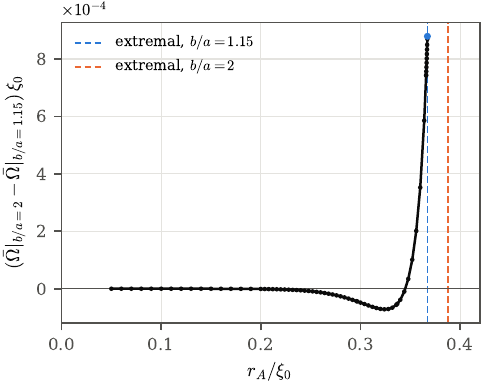}
\caption{The onset curve of the lowest co-rotating mode $(n_1,n_2)=(2,2)$ of
Fig.~\ref{fig:Onset} for the two ratios, $\lambda=-1$ ($\xi_0=1$). Left: the mean angular
velocity at the onset, $\bar\Omega\xi_0=(\Omega^{\rm H}_1+\Omega^{\rm H}_2)\xi_0/2$, against $r_A$, $b/a=1.15$ (solid) and $2$ (dotted), from the small-BH threshold
$\bar\Omega\xi_0=2.75$ (thin dotted) to the end on the extremal curve of each ratio (dashed;
dots: the ends computed at extremality, Table~\ref{tab:Onset}). Right: the difference of the
two curves at equal $r_A$, $(\bar\Omega|_{b/a=2}-\bar\Omega|_{b/a=1.15})\xi_0$, in units of $10^{-4}$, up to the
extremal BH of $b/a=1.15$ (dot), where it is $8.8\times10^{-4}$; the dashed lines mark the
extremal BHs at which the two curves end.}
\label{fig:OnsetRatio}
\end{figure}

\begin{table}[htbp]
\centering
\small
\begin{tabular}{cccccc}
\hline
 & start & \multicolumn{2}{c}{end, $b/a=1.15$} & \multicolumn{2}{c}{end, $b/a=2$} \\
$\bar n$ & $\bar\Omega\xi_0$ & $r_A$ & $\bar\Omega\xi_0$ & $r_A$ & $\bar\Omega\xi_0$ \\
\hline
$2$ & $2.7500$ & $0.367$ & $2.7440$ & $0.388$ & $2.7410$ \\
$3$ & $2.1667$ & $0.491$ & $2.1592$ & $0.530$ & $2.1546$ \\
$4$ & $1.8750$ & $0.597$ & $1.8669$ & $0.664$ & $1.8610$ \\
$5$ & $1.7000$ & $0.691$ & $1.6918$ & $0.801$ & $1.6848$ \\
$6$ & $1.5833$ & $0.775$ & $1.5753$ & $0.953$ & $1.5673$ \\
$7$ & $1.5000$ & $0.854$ & $1.4922$ & $1.144$ & $1.4833$ \\
$8$ & $1.4375$ & $0.926$ & $1.4299$ & $1.449$ & $1.4203$ \\
$9$ & $1.3889$ & $0.995$ & $1.3816$ & $3.258$ & $1.3713$ \\
\hline
\end{tabular}
\caption{The start and the end of the onset curves of Fig.~\ref{fig:Onset}, for the
co-rotating VV modes $(n_1,n_2)=(\bar n,\bar n)$, $\ell_i=\bar n-1$, and $\lambda=-1$ ($\xi_0=1$). Start:
the small-BH threshold $\bar\Omega\xi_0=(2\bar n+7)/(2\bar n)$, i.e.\ $\omega_{\rm SR}\xi_0=L+9$ with
$L=2\bar n-2$, the same for both ratios. End: the extremal BH at which the curve meets the
curve of extremal BHs (the dots of Fig.~\ref{fig:Onset}), computed at extremality
(App.~\ref{sec:MethodOnsets}).}
\label{tab:Onset}
\end{table}

\section{Summary and discussion}\label{sec:Summary}

We have shown that the vector-vector perturbations of Kerr-AdS black holes with partially
equal angular momenta decouple and separate. We have written out the
even-dimensional case. The odd-dimensional case can be treated in the same
way~\cite{Fpaper}. These perturbations exist
only when the rotation parameters form at least two groups. Their equation reduces to a master
equation on the fiber of the bundle structure of the background, with a potential of
St\"{a}ckel form. The angular equations are
Fuchsian for $\lambda\ne0$. With the
tensor perturbations~\cite{OotaYasui,Fpaper}, they carry the analysis of the black holes
with equal angular momenta~\cite{KLR} over to rotation parameters that form several groups.

For the ten-dimensional black hole with two pairs of equal rotation parameters and vanishing
cosmological constant, the fundamental quasinormal modes of the lowest VV modes and of the
higher modes of Sec.~\ref{sec:HigherModes} remain damped up to and including the extremal
BH.\footnote{At extremality there is also an instability of a different kind, known as the Aretakis instability~\cite{AretakisRN1,AretakisRN2,AretakisHorizon,LuciettiReall,MurataExtreme,MurataReallTanahashi}, which we have not examined.} Near extremality a tower of zero-damped modes appears and modulates the co-rotating
fundamental modes. The heuristic law~\eqref{ModulationLaw} describes this modulation and
applies to the Kerr black hole as well. The superradiant amplification is at most about
$3\times10^{-3}$. On the same BHs the tensor modes~\cite{Fpaper} with a
comparable superradiant bound $\omega_{\rm SR}$ are amplified by the same order of magnitude. The
amplification is thus set mainly by $\omega_{\rm SR}$ rather than by the type of perturbation.

In anti-de Sitter space each co-rotating mode with equal azimuthal numbers is superradiantly unstable above a threshold
of the mean angular velocity of the horizon. This threshold is fixed, to about $1\%$, by
a normal mode of anti-de Sitter space. The lowest counter-rotating modes are unstable only
for very small BHs, which the co-rotating modes already destabilize. As the azimuthal
number grows, the thresholds tend to $\bar\Omega\xi_0=1$, so that every nearly extremal BH
of the two families is unstable to sufficiently high co-rotating modes. For unequal
azimuthal numbers the onsets are expected to approach the normal modes as well.
The sector of the VV modes is then unstable at any fixed size beyond the bound of
Hawking and Reall~\cite{HawkingReall}, that is, whenever the BH rotates faster than
light on the conformal boundary. The same holds for the tensor modes with equal angular momenta~\cite{KLR}.
Near extremality, modes that violate the effective Breitenlohner-Freedman bound of the throat
add unstable overtones, without changing which BHs are unstable.

These results are limited in several respects. The numerical analysis covers the
ten-dimensional black hole on two families with a fixed ratio of the rotation parameters,
for vanishing and negative cosmological constant, and only the sector of angular solutions
without nodes. For vanishing cosmological constant we followed the fundamental quasinormal
modes. For negative cosmological constant we located the onsets of the instability but did
not compute the growth rates above them. For high modes these rates are expected to be
only exponentially small~\cite{KLR}. The modulation law rests on a heuristic matching of the
throat to the exterior and leaves its coefficient $\mathcal{C}$ undetermined. For BHs of finite size, the approach of
the onsets to the normal modes at large azimuthal number is supported only by
an estimate, not by a proof. We have checked it numerically only for the co-rotating modes, up to
$\bar n=24$ (App.~\ref{sec:LargeQFinite}). Two of our conclusions depend on it. The first is the instability
beyond the bound of Hawking and Reall, which requires unequal azimuthal numbers. The second
is the instability of the largest nearly extremal BHs of either family, which lies beyond the reach of our
computations. Finally, the VV perturbations form only one sector. The stability of the
black hole as a whole is decided by the other perturbations as well.

Besides settling these points, several directions are left for future work. The numerical analysis can be extended
to odd dimensions, where the smallest case is $D=9$, and to black holes with more factors ${\mathbb C}P^{m_i}$ or larger $m_i$,
where the vector harmonics form the whole tower~\eqref{VectorHarmonic}. It can also be
extended to positive cosmological constant, where the decay rates of the quasinormal modes are related to strong cosmic censorship (see e.g.~\cite{CardosoSCC,DiasEperonReallSantos,DaveyDiasRodgersSantos}). The perturbations of scalar and vector type on the factors ${\mathbb C}P^{m_i}$
are not described by the master equation. They remain to be studied, in particular for
possible instabilities at vanishing cosmological constant, where the VV modes remain damped. For equal angular momenta such instabilities
were found in the scalar sector~\cite{DFMR,HartnettSantos,DHS}. On the side of the formulation, the direct separation of spin-2 fields was
achieved in four dimensions~\cite{GSW}. Its extension to the Kerr-NUT-(A)dS family in all
dimensions has been announced. The separation rests on the principal tensor, whose
eigenvalues are functionally independent in that family. Our backgrounds belong to the
wider generalized Kerr-NUT-(A)dS class~\cite{HOY,OotaYasui,PolaskovaKrtous}, in which some of
these eigenvalues are constant. If the separation extends to this class, it may also
describe the perturbations of scalar and vector type, which our master equation does not.
It would also be interesting to see how our tensor and VV perturbations are represented in
that formulation. Finally, the endpoint of the superradiant instability of
the tensor modes with equal angular momenta was suggested to be a stationary black hole that
is not axisymmetric~\cite{KLR}. Black holes with a single Killing vector field branch
from the onset of the instability~\cite{DSW,IshiiMurata}. The VV modes, which break the
symmetry of two factors ${\mathbb C}P^{m_i}$ at once, raise the same question.

\acknowledgments

We would like to thank Masashi Kimura, Keiju Murata, Takaaki Ishii, Hiroyuki Nakano,
Masato Nozawa and Hirotaka Yoshino for valuable comments. Writing and running the numerical
codes and the symbolic checks used in this paper, preparation of the figures, and drafting
the manuscript were supported by Anthropic Claude Code. The work of N.~T. was supported in
part by JSPS KAKENHI Grant Nos.~JP22H05111 and JP25K07282.

\appendix

\section{Derivation of the master equation}\label{sec:Derivation}

We sketch the reduction of \eqref{Lichnerowicz} to \eqref{MasterEquation}; the
computation is given in full, together with the tensor perturbations, in~\cite{Fpaper}.

\runin{\it Frame and connection.} We use the frame \eqref{Frame}, in the
Euclideanized coordinates, with $\tilde J^{(i)}$ the complex structure of ${\mathbb C}P^{m_i}$. The fiber
part is the off-shell Kerr-NUT-(A)dS metric; the connections ${\bm A}_{(i)}$ enter only
through the ${\bm\theta}_i$, so that the fibers are isometric to one another and the vectors
along the base are lifted horizontally,
$\tilde{\bm e}^{(i)}_{\alpha_i}\to\tilde{\bm e}^{(i)}_{\alpha_i}+2{\bm A}_{(i)}(\tilde{\bm e}^{(i)}_{\alpha_i})\partial_{\psi_i}$.
The connection 1-forms split into fiber, base and mixed blocks. The mixed blocks contain
the warp gradients ${\bm e}_\mu\log\sqrt{f^{(i)}}$ and, through $d{\bm A}_{(i)}={\bm\Omega}_{(i)}$, the
twist \eqref{Twist}; the base block is the connection of ${\mathbb C}P^{m_i}$ corrected by the
same two quantities.

\runin{\it Transversality and gauged harmonics.} On the Killing phases the horizontally lifted
derivatives along ${\mathbb C}P^{m_i}$ become gauged derivatives of charge $Q_i=-n_i$, so the
harmonics in \eqref{VVAnsatz} are gauged rather than ordinary. With all components other
than $h_{(i,\alpha_i),(j,\beta_j)}$ vanishing, the trace vanishes identically and the
transverse condition becomes the transversality of ${\mathbb V}^{(i)}$ and ${\mathbb V}^{(j)}$; the
condition contracted with $\tilde J$, which~\cite{KLR} impose in addition, follows for a
harmonic of definite type $\epsilon_i$.

\runin{\it The components of the equation.} With these conditions, the components of
$(\Delta_L-2(D-1)\lambda)h$ along the fiber and the mixed directions are combinations of the
trace and of the (ordinary and $\tilde J$-contracted) divergences, and vanish. The
remaining components, along the base, are
\begin{align}\label{LichBaseVV}
 &\bigl(\Delta_L-2(D-1)\lambda\bigr)h_{(i,\alpha_i),(j,\beta_j)}
 =-\Bigl(\nabla_{\mathcal F}^2
 +2\sum_{k=1}^{n-1}m_k\bigl({\bm e}_\mu\log\sqrt{f^{(k)}}\bigr){\bm e}_\mu\Bigr)h_{(i,\alpha_i),(j,\beta_j)}
 \nonumber\\
 &\quad-2{\bm v}_{(i)}\tilde J^{(i)}_{\alpha_i\gamma_i}h_{(i,\gamma_i),(j,\beta_j)}
 -2{\bm v}_{(j)}\tilde J^{(j)}_{\beta_j\gamma_j}h_{(i,\alpha_i),(j,\gamma_j)}
 \nonumber\\
 &\quad+2\Bigl(\bigl\|{\bm v}_{(i)}\bigr\|^2+\bigl\|{\bm v}_{(j)}\bigr\|^2\Bigr)h_{(i,\alpha_i),(j,\beta_j)}
 +4\bigl\langle {\bm v}_{(i)},{\bm v}_{(j)}\bigr\rangle\,
 \tilde J^{(i)}_{\alpha_i\gamma_i}\tilde J^{(j)}_{\beta_j\delta_j}h_{(i,\gamma_i),(j,\delta_j)}
 \nonumber\\
 &\quad-\biggl(\frac{({\mathcal D}^V_{(i)})^2}{f^{(i)}}+\frac{({\mathcal D}^V_{(j)})^2}{f^{(j)}}
 +\sum_{k\ne i,j}\frac{({\mathcal D}^S_{(k)})^2}{f^{(k)}}\biggr)h_{(i,\alpha_i),(j,\beta_j)}
 \nonumber\\
 &\quad+\Bigl({\bm e}_\mu\log\sqrt{f^{(i)}}-{\bm e}_\mu\log\sqrt{f^{(j)}}\Bigr)^2h_{(i,\alpha_i),(j,\beta_j)} \,,
\end{align}
where $-({\mathcal D}^V_{(i)})^2$ and $-({\mathcal D}^S_{(k)})^2$ are the gauged rough Laplacians
on vectors and scalars. The first line is the fiber part of the Laplacian of ${\mathcal M}$,
the derivative of the volume factor $\prod_k(f^{(k)})^{m_k}$ of the base included; the
twist terms come from the mixed connection; and the last term, which has no counterpart
for the tensor perturbations, comes from the different warping of the two factors that
carry the indices.

\runin{\it The master equation.} For the ansatz \eqref{VVAnsatz} the type conditions
$\tilde J^{(i)}{\mathbb V}^{(i)}=-\sqrt{-1}\epsilon_i{\mathbb V}^{(i)}$ turn the $\tilde J$'s into
$-\sqrt{-1}\epsilon_i$, and the Laplacians into $E^{(i)}_v$, $E^{(j)}_v$ and $E^{(k)}_s$.
The vectors ${\bm v}_{(i)}$ and ${\bm v}_{(j)}$
act on the phases by multiplication, since each ${\bm e}_{\hat\mu}$ acts as
\begin{equation*}
 {\bm e}_{\hat\mu}\,e^{-i\omega t+i\sum_kn_k\psi_k}
 =\sqrt{-1}\,\sqrt{P_\mu}\,\frac{\prod_k(x_\mu^2-\xi_k^2)}{X_\mu}
 \left(\omega+(1+\lambda x_\mu^2)\sum_{k=1}^{n-1}\frac{\xi_kn_k}{x_\mu^2-\xi_k^2}\right)
 e^{-i\omega t+i\sum_kn_k\psi_k}
\end{equation*}
for $\mu=1,\dots,n$. Equation~\eqref{LichBaseVV} becomes
${\mathcal E}_W\Phi$ times the harmonics, with $W$ of \eqref{WVV}. No constant term remains:
$-2(D-1)\lambda$ was moved to the left from the start.

\runin{\it St\"{a}ckel form and separation.} The warp functions satisfy
\begin{equation}\label{PartialFractions}
 \frac{1}{f^{(k)}}=\frac{(-1)^{n+1}}{C_k}\sum_{\mu=1}^n\frac{P_\mu}{X_\mu(x_\mu^2-\xi_k^2)}
 =-(1+\lambda\xi_k^2)\xi_k^2u_k\sum_{\mu=1}^n\frac{P_\mu}{X_\mu(x_\mu^2-\xi_k^2)} \,,
\end{equation}
an identity that holds because the product in \eqref{Warp} has $n$ factors, and
${\bm v}_{(i)}$, $\|{\bm v}_{(i)}\|^2$, $\langle {\bm v}_{(i)},{\bm v}_{(j)}\rangle$ and the last term of
\eqref{WVV} are likewise sums over $\mu$ of $P_\mu$ times functions of $x_\mu$ alone. Hence
$W=\sum_\mu{\mathcal U}_\mu(x_\mu)P_\mu$. For a potential of this form, the operator
${\mathcal E}_W$ commutes with $n-1$ second-order operators built from the Killing tensors of the
fiber, whose joint eigenfunctions are products $\prod_\mu\Phi_\mu(x_\mu)$ times the phases;
since $\sum_\mu x_\mu^{2l}/U_\mu=\delta_{l,n-1}$ for $0\le l\le n-1$, each $\Phi_\mu$ obeys an
ordinary differential equation with $n-1$ free constants $b_l$, which is
\eqref{SeparatedEquation} with \eqref{VVPotential}.

\section{Indices of the angular equation}\label{sec:Indices}

This appendix derives the indices~\eqref{IndexAxis}, on which the boundary
conditions on the angular factors in Sec.~\ref{sec:BC} rest. The computation for the tensor
and the VV perturbations together is in~\cite{Fpaper}. At $x_\mu=\pm\xi_k$ ($k=1,\dots,n-1$)
the coefficient of $d\Phi_\mu/dx_\mu$ in
\eqref{SeparatedEquation} is $(1+m_k)/(x_\mu\mp\xi_k)$ to leading order. The indices are
therefore the roots of $\varrho^2+m_k\varrho+q_k=0$, where $q_k$ is the coefficient of
$(x_\mu\mp\xi_k)^{-2}$ in $V_\mu$. For $k\ne i,j$ only the first term and the $E^{(k)}$ term of
\eqref{VVPotential} have double poles, as for a scalar field. The $b_l$ term has a simple pole
through $X_\mu$, and the VV terms have at most a simple pole. With
$E^{(k)}_s=\ell_k(\ell_k+2m_k)-n_k^2$ this gives $q_k=-\ell_k(\ell_k+2m_k)/4$, and the indices
are $\ell_k/2$ and $-m_k-\ell_k/2$.

At $x_\mu=\pm\xi_i$ two of the VV terms also have double poles. The term
$-(x_\mu^2+2\xi_i^2)/(x_\mu^2-\xi_i^2)^2$ contributes $-3/4$ to $q_i$, and the term linear in
$\epsilon_i$ contributes $\epsilon_iQ_i/2$. The eigenvalue $E^{(i)}_v$ of \eqref{VectorHarmonic}
is the scalar eigenvalue with the same $\ell_i$ plus $-3+2\epsilon_iQ_i$. Since the $E^{(i)}$
term enters $q_i$ with the factor $-1/4$, it contributes $(3-2\epsilon_iQ_i)/4$ more than for a
scalar field. The three contributions cancel. Hence $q_i$ and the indices, $\ell_i/2$ and
$-m_i-\ell_i/2$, are those of a scalar field. The same holds at $x_\mu=\pm\xi_j$.

For $\lambda\ne0$ the VV terms change neither the indices at $x_\mu=\pm\xi_0$ nor
those at infinity. At $\pm\xi_0$ the first term of \eqref{VVPotential} has a double pole,
which gives the indices $\pm\omega\xi_0/2$. Of the VV terms only the one linear in
$\epsilon_i,\epsilon_j$ is singular there, and its pole is simple. At infinity the other three VV terms cancel at order $x_\mu^{-2}$, and
the term linear in $\epsilon_i,\epsilon_j$ is of order $x_\mu^{-4}$. For $\lambda=0$ this term
falls off only as $-2\omega(\epsilon_i\xi_i+\epsilon_j\xi_j)/x_\mu^2$. In the radial equation,
where $x_n^2=-r^2$, it adds $2\omega(\epsilon_i\xi_i+\epsilon_j\xi_j)$ to the constant
$k_\infty$ of Sec.~\ref{sec:BC}.

\section{Numerical method and checks}\label{sec:Method}

The two angular equations, \eqref{SeparatedEquation} with \eqref{PotentialTenD} for
$\mu=1,2$, contain $\omega$ and the two separation constants $(b_0,b_1)$, but not the mass $M$,
which enters only the radial equation~\eqref{Radial} through $F$ of \eqref{MetricTenD}. Since there
are as many angular equations as constants, the problem is solved in two steps. For a given
$\omega$ the angular equations fix $(b_0,b_1)$ as functions of $\omega$
(App.~\ref{sec:MethodPolar}). With these constants the radial equation, with its boundary
conditions, is a condition on $\omega$ alone (App.~\ref{sec:MethodRadial}).

\subsection{Angular equations}\label{sec:MethodPolar}

For given $\omega$ the constants $(b_0,b_1)$ are found from the two angular
equations taken together. Each equation is discretized spectrally
(Chebyshev) on its interval, $-\xi_1\le x_1\le\xi_1$ or $\xi_1\le x_2\le\xi_2$, with the
regular index $\ell_k/2$ of \eqref{IndexAxis} imposed at both ends. The pair
$(b_0,b_1)$ is continued in $\omega$ from the ground state at $\omega=0$. The result agrees
with an independent shooting solution. As $\xi_2\to1$ the end $x_2=\xi_2$ of the second
interval approaches the singular point $x_2=\xi_0$; the interval is then mapped so as to cluster
the collocation points there.

For the co-rotating modes of large $\bar n$ (App.~\ref{sec:LargeQFinite}) the
continuation in $\omega$ is numerically difficult, and we compute the pair directly at the
required real $\omega$. For given $b_1$, each angular equation is an eigenvalue problem for
$b_0$ on its interval; let $b_0^{(1)}(b_1)$ and $b_0^{(2)}(b_1)$ be the eigenvalues with a
node-free eigenfunction on the first and the second interval. We solve
$b_0^{(1)}(b_1)=b_0^{(2)}(b_1)$ for $b_1$ by bisection, so that $b_0$ becomes the common
value. Where the continuation also works, the two methods agree to $10^{-11}$.

\subsection{Radial equation}\label{sec:MethodRadial}

The radial equation~\eqref{Radial} is integrated outward from the horizon,
starting from the Frobenius series of the ingoing solution,
$R=(r-r_h)^{-i\rho_H}\sum_{k\ge0}a_k(r-r_h)^k$ with $\rho_H$ of \eqref{IndexHorizon}.
The conditions at infinity, which differ from problem to problem, are those of
Table~\ref{tab:BC}.

\subsubsection{Quasinormal modes}\label{sec:MethodQNM}

For $\lambda=0$ the ingoing solution
is integrated along the real axis from the horizon to $r=3r_h$, and from there into the
complex $r$-plane along the line $r=3r_h+i\,{\rm sgn}({\rm Re}\,\omega)\,s$, $s\ge0$, up to
$s=30/|\omega|+10r_h$. At that point it is decomposed as $R=c_1R_++c_2R_-$, where
$R_\pm=e^{\pm i\omega r}r^{p_\pm}\sum_{k\ge0}a^\pm_kr^{-k}$, with the powers $p_\pm$ and the
coefficients $a^\pm_k$ fixed by \eqref{Radial}, are the asymptotic series at
infinity of the two Hankel-function terms of Sec.~\ref{sec:BC},
each truncated at its smallest term. The quasinormal frequencies are the zeros of
the coefficient $c_2(\omega)$ of the incoming wave $R_-$, which is the condition $c_2=0$ of
Table~\ref{tab:BC}. They are found by the secant method and continued in $q$.

The path leaves the real axis because there, for ${\rm Im}\,\omega<0$,
the outgoing wave grows like $e^{|{\rm Im}\,\omega|\,r}$ and swamps the incoming one, so that
$c_2$ cannot be read off at a large real $r$; along the line above, the outgoing wave decays
like $e^{-|{\rm Re}\,\omega|\,s}$ and the incoming one grows, and $c_2$ is obtained
accurately. Imposing the condition in the complex $r$-plane for this reason goes back to
Refs.~\cite{FromanEtAl92,Andersson92,GlampedakisAndersson}.

For $\lambda=-1$ infinity is a regular singular point, and the normalizable
solution, $R\sim r^{1-2(|m|+n)}$, is given there by its Frobenius series. It is started from
that series at a large radius and integrated inward, while the ingoing solution is integrated
outward from the horizon. A quasinormal mode is a value of $\omega$ at which the two
solutions coincide up to a constant factor, that is, at which their Wronskian vanishes; the
Wronskian is evaluated at a radius between the horizon and infinity. These quasinormal
frequencies are used to examine the onsets (App.~\ref{sec:MethodOnsets}), and are
found by the secant method starting from $\omega_{\rm SR}$ at the onset.

\subsubsection{Amplification}\label{sec:MethodAmp}

For each real $\omega$ the angular constants are found as in
App.~\ref{sec:MethodPolar}, and the ingoing solution, normalized by $a_0=1$ in its
Frobenius series, is integrated outward along the real axis to
$r_\infty=2\max(60r_h,40/\omega)$. There $R$ and $R'$ are matched to
$A_{\rm out}R_++A_{\rm in}R_-$, with the asymptotic series $R_\pm$ of
App.~\ref{sec:MethodQNM}, which gives the two amplitudes.

Since $Z^2-1$ can be very small (below $2\times10^{-11}$ for the counter-rotating
mode), it is not computed as $|A_{\rm out}/A_{\rm in}|^2-1$, which would lose it to
cancellation, but from the flux $F(\bar RR'-R\bar R')$, which is independent of $r$ for real
$\omega$~\cite{TeukolskyPress,BritoCardosoPani}. Its value at the horizon, $-2i\rho_HF'(r_h)$, equals that at infinity,
$2i\omega(|A_{\rm out}|^2-|A_{\rm in}|^2)$, so that by \eqref{IndexHorizon} and \eqref{Horizon}
\begin{equation}\label{AmpFluxZ}
 Z^2-1=\frac{\omega_{\rm SR}-\omega}{\omega}\,\frac{\prod_j(r_h^2+\xi_j^2)^{m_j+1}}{|A_{\rm in}|^2} \,,
\end{equation}
in which only $|A_{\rm in}|$ comes from the numerical solution.

\subsubsection{The extremal \texorpdfstring{black hole}{black hole}}\label{sec:MethodExtremal}

At the exactly extremal BH ($\lambda=0$, $q=1$) $r_h$ is a double root of $F$,
$F\simeq F_2\zeta^2$ with $\zeta=r-r_h$ (App.~\ref{sec:ZDM}). For $\omega\ne\omega_{\rm SR}$
the horizon is then an irregular singular point of \eqref{Radial}. We still integrate
\eqref{Radial} directly, as for $q<1$,\footnote{The quasinormal modes of exactly
extremal BHs have been computed with a continued fraction built on a series about the ordinary
point $r=2r_h$~\cite{OnozawaEtAl,Richartz2016}. That series converges at both the horizon and
infinity only if every other singular point lies at ${\rm Re}\,r<r_h$, but here $F$ has zeros with
${\rm Re}\,r>r_h$.} but the Frobenius series at the horizon is replaced by the asymptotic series
\begin{equation}\label{ExtremalSeries}
 R=e^{\chi/\zeta}\,\zeta^{-p}\sum_{k\ge0}\tilde a_k\,\zeta^k \,, \qquad
 \chi=\frac{ic_h}{F_2}\,(\omega-\omega_{\rm SR}) \,,
\end{equation}
with $c_h$ of App.~\ref{sec:ZDM}; substituting it into \eqref{Radial} fixes the constant
$p$ and the coefficients $\tilde a_k$ one after another. This is the ingoing solution,
$e^{\chi/\zeta}=e^{-i(\omega-\omega_{\rm SR})r_*}$, where the tortoise coordinate
$r_*$, $dr_*/dr\simeq c_h/F$ near the horizon, behaves as $r_*\simeq-c_h/(F_2\zeta)$; the
outgoing one behaves as $e^{-\chi/\zeta}$. The sum in \eqref{ExtremalSeries} diverges for every
$\zeta\ne0$: the series is asymptotic, not convergent. Its terms first decrease and then,
beyond $k\simeq|\chi/\zeta|$, grow without bound. We therefore evaluate \eqref{ExtremalSeries}
by summing the terms only as long as they decrease, up to the smallest one. The error is then
of the size of that term, about $e^{-|\chi/\zeta|}$, so the sum is accurate only close to
the horizon, where $|\chi/\zeta|$ is large.

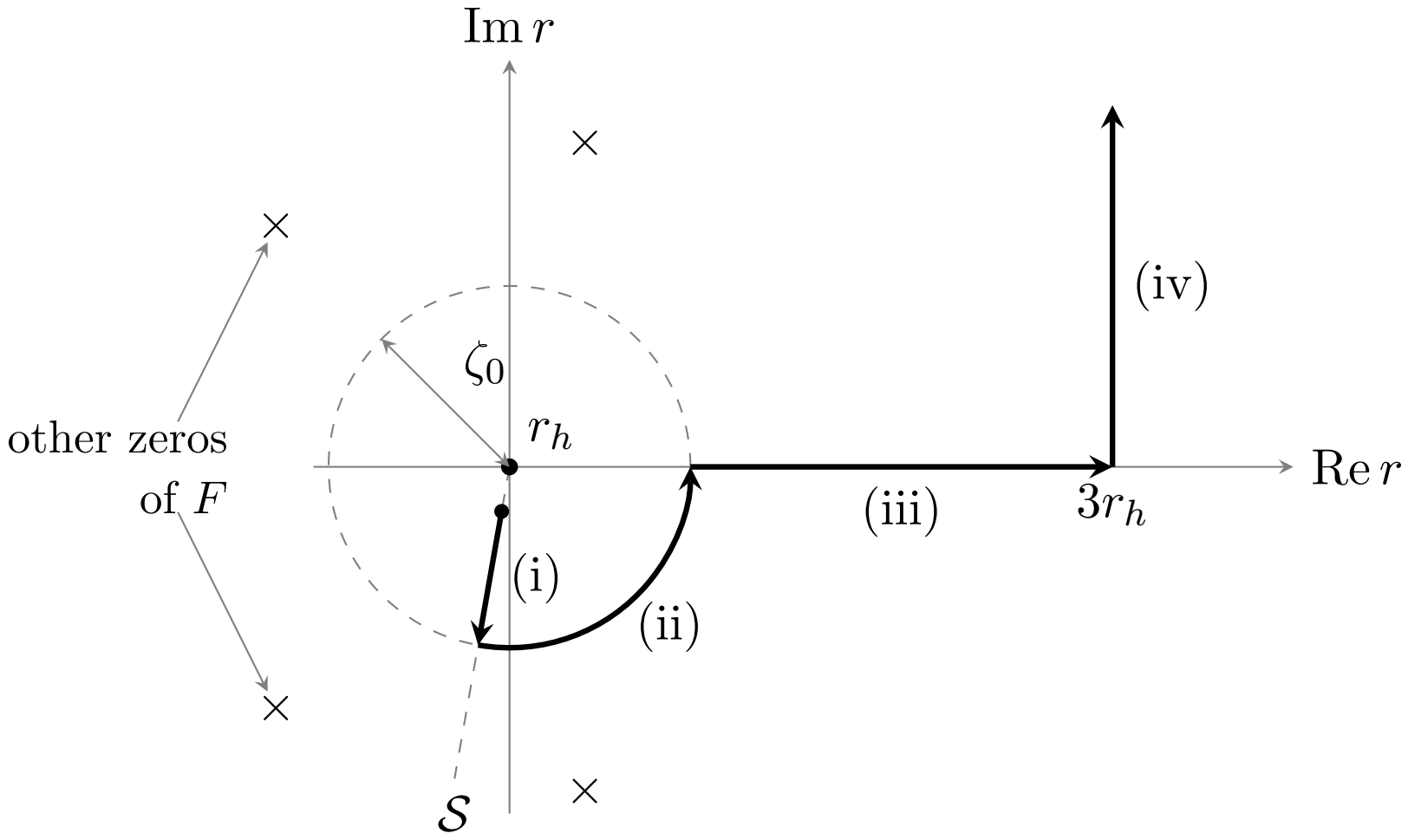
\begin{figure}[htbp]
\centering
\begin{tikzpicture}[scale=1.15,>=stealth]
 \draw[->,gray] (-1.3,0) -- (5.2,0) node[right,black] {${\rm Re}\,r$};
 \draw[->,gray] (0,-2.3) -- (0,2.7) node[above,black] {${\rm Im}\,r$};
 \draw[gray,dashed] (0,0) circle (1.2);
 \draw[gray,dashed] (0,0) -- (-100:2.1) node[below,black] {$\mathcal S$};
 \fill (0,0) circle (1.6pt) node[above right] {$r_h$};
 \node at (-1.55,1.6) {$\times$}; \node at (-1.55,-1.6) {$\times$};
 \node[left,font=\small,align=right] at (-1.75,0) {other zeros\\ of $F$};
 \draw[gray,->,shorten >=4pt] (-2.2,0.3) -- (-1.55,1.6);
 \draw[gray,->,shorten >=4pt] (-2.2,-0.3) -- (-1.55,-1.6);
 \node at (0.5,2.15) {$\times$}; \node at (0.5,-2.15) {$\times$};
 \draw[very thick,->] (-100:0.3) -- (-100:1.2) node[midway,right] {(i)};
 \fill (-100:0.3) circle (1.4pt);
 \draw[very thick,->] (-100:1.2) arc (-100:0:1.2);
 \node at (-45:1.5) {(ii)};
 \draw[very thick,->] (1.2,0) -- (4,0) node[midway,below] {(iii)};
 \node[below] at (4,0) {$3r_h$};
 \draw[very thick,->] (4,0) -- (4,2.4) node[midway,right] {(iv)};
 \draw[<->,gray] (0,0) -- (135:1.2) node[midway,above right,black] {$\zeta_0$};
\end{tikzpicture}
\caption{The path of integration for the exactly extremal BH in the complex
$r$-plane, drawn for ${\rm Re}\,\omega>0$ and $\omega-\omega_{\rm SR}$ near the
positive real axis, for which $\mathcal S$ of \eqref{ExtremalRay} points nearly straight down. The
dot on $\mathcal S$ is the starting point, where the series \eqref{ExtremalSeries} gives $R$ and
$R'$. Parts (iii) and (iv) are the same as those for $q<1$. Crosses: the zeros of $F$ other than $r_h$. The figure is not to scale.}
\label{fig:ExtremalPath}
\end{figure}

The initial values so obtained have a small error, which contains a small
admixture of the outgoing solution. This admixture can be strongly amplified only close to the
horizon, where the two solutions behave as $e^{\pm\chi/\zeta}$ and their ratio
$|e^{-2\chi/\zeta}|$ changes by exponentially large factors. On the real axis, for
${\rm Im}\,\omega<0$, the ratio, $e^{-2c_h|{\rm Im}\,\omega|/(F_2\zeta)}$, grows as $\zeta$
increases, so integrating outward from near the horizon would amplify the admixture
enormously. On the half-line
\begin{equation}\label{ExtremalRay}
 \mathcal S:\quad \zeta=-|\zeta|\,\frac{\chi}{|\chi|}
\end{equation}
of the complex $\zeta$-plane (labeled $\mathcal S$ in Fig.~\ref{fig:ExtremalPath}) the ratio is
$e^{2|\chi|/|\zeta|}$ instead, which decreases as $|\zeta|$ grows, as along the line used at
infinity in App.~\ref{sec:MethodQNM}~\cite{FromanEtAl92,Andersson92,GlampedakisAndersson}. The solution is therefore
taken through the near-horizon region along $\mathcal S$, and only then brought back to the
real axis. The path, shown in the complex $r$-plane in Fig.~\ref{fig:ExtremalPath}, has four
parts:
(i) along $\mathcal S$, from $|\zeta|=|\chi|/40$, where the series gives the initial values of
$R$ and $R'$ with an error of about $e^{-40}$, below the double-precision rounding error, out
to $|\zeta|=\zeta_0$;
(ii) along the circle $|\zeta|=\zeta_0$ from $\mathcal S$ to the real axis, at $r=r_h+\zeta_0$;
(iii) along the real axis to $r=3r_h$;
(iv) along the line $r=3r_h+i\,{\rm sgn}({\rm Re}\,\omega)\,s$, at whose end $R$ is decomposed
as $c_1R_++c_2R_-$.
Parts (iii) and (iv) are the path of App.~\ref{sec:MethodQNM}; only (i) and (ii) are
new. The radius $\zeta_0$, 0.3 times the distance from $r_h$ to the nearest other zero of $F$,
keeps the circle away from the other singular points of \eqref{Radial}.

For $(2,\pm2)$ the values at $q=1$ are checked against those of nearly extremal
BHs, $q\le0.999$, computed with an independent code (the shooting from the non-degenerate horizon
of App.~\ref{sec:MethodQNM}, in multiple precision); extrapolated to $q=1$, these agree
with the values at $q=1$ to better than $10^{-7}$.

The amplification of the extremal BH is computed using the same integration
path, with (iv) replaced by the real axis, and decomposing the solution at infinity as in
App.~\ref{sec:MethodAmp}. Equation~\eqref{AmpFluxZ} holds unchanged, with $R$ normalized by
$\tilde a_0=1$ in \eqref{ExtremalSeries}. The maximum over $\omega$ of $Z^2-1$, given in
Tables~\ref{tab:Amp} and~\ref{tab:Excited}, changes little between
$q=1-10^{-5}$ and $q=1$, by less than $10^{-5}$ of its value.

\subsection{Onsets}\label{sec:MethodOnsets}

The onsets are those of the asymptotically anti-de Sitter BHs, $\lambda=-1$ ($\xi_0=1$) as in
Sec.~\ref{sec:AdSOnset}. Figure~\ref{fig:Onset} is computed at fixed $r_A$: for given $r_A$ and $b/a$ we
vary $\xi_1$, with $\xi_2=(b/a)\xi_1$, determine $r_h$ from the definition of $r_A$
(Sec.~\ref{sec:OnsetCoRotating}), and locate the zeros of the Wronskian at
$\omega=\omega_{\rm SR}$. For both ratios $\bar\Omega$ increases monotonically with $\xi_1$ at
fixed $r_A$, so that increasing $\xi_1$ is increasing $\bar\Omega$ in Fig.~\ref{fig:Onset}.

At a zero a quasinormal frequency lies on the real axis, but the zero alone does not tell in
which direction it crosses. The direction can change along a curve of zeros only where the
crossing degenerates, that is, where two zeros merge and the curve turns back; the curves of
Fig.~\ref{fig:Onset} do not turn back. The direction is therefore the same all along a curve,
and any one of its points fixes it. For the lowest radial overtone of each mode the argument of
Sec.~\ref{sec:AdSOnset} fixes it: every quasinormal frequency of a slowly rotating BH has
${\rm Im}\,\omega<0$, so the first zero met as $\xi_1$ increases is a crossing into the upper
half-plane. As a check we also computed the quasinormal frequency
(App.~\ref{sec:MethodQNM}) on either side of the zeros, at $\xi_1(1\pm10^{-3})$: at every
zero at which the sign of ${\rm Im}\,\omega$ could be resolved, including those of the higher
overtones (Sec.~\ref{sec:OnsetOvertones}) and those near extremality, the mode crosses into the
upper half-plane.

The end of an onset curve
is computed at extremality. There, at $\omega=\omega_{\rm SR}$, the horizon is a regular
singular point of \eqref{Radial} with the exponents $-\Delta_\pm$ of
\eqref{AdS2EquationV}; at the ends $\gamma_h<0$, so the solution $\zeta^{-\Delta_-}$
vanishes at the horizon, and the end is the zero of its Wronskian with the solution
normalizable at infinity. The onsets at fixed $(r_h-r_-)/r_h=\epsilon$ approach this end linearly in
$\epsilon$, as far as we have checked; the curves of
Fig.~\ref{fig:Onset} are computed down to $\epsilon=10^{-4}$ and joined to the end
computed at extremality.

\subsection{Convergence and checks}\label{sec:MethodChecks}

At representative points of each problem (quasinormal modes up to $q=0.995$,
amplification up to $q=0.999$, and onsets), changing each numerical parameter in turn (series order,
starting point, matching radius, tolerances, angular resolution) changes the results by less
than $10^{-6}$ in relative terms. Closer to extremality the quasinormal modes are
checked as described in App.~\ref{sec:MethodExtremal}; the zero-damped modes far from the
real axis, $|{\rm Im}\,\omega|>1$, are accurate to $10^{-4}$ (estimated by comparing the spectral method of App.~\ref{sec:ZDM} on 110, 130 and 150 collocation points), and the onset of $\bar n=9$ for
$b/a=2$, whose second angular interval approaches the singular point $x_2=\xi_0$, to $10^{-5}$.

The code reproduces several known results. At $q=0$, the $L=2$ quasinormal mode
of the ten-dimensional Schwarzschild-Tangherlini black hole is $\omega=3.5512951-0.8714157i$
($M=1$). This agrees with an independent computation on the real axis with 60 digits, and with
the value $3.5513-0.8714i$ of Ref.~\cite{BaticDutykh} to all the digits given. For the
seven-dimensional tensor mode of~\cite{KLR} we recover their largest amplification factor,
$1.115$; the true maximum, which falls between the frequencies they appear to have sampled, is
$1.1213$. For small anti-de Sitter BHs, the onset of the lowest mode tends to the normal mode,
$\omega_{\rm SR}\xi_0\to L+9=11$; at $r_A=0.05$, $11-\omega_{\rm SR}\xi_0=2\times10^{-8}$.

\subsection{Amplification of the Kerr black hole}\label{sec:MethodKerr}

For the comparison in footnote~\ref{fn:KerrAmp} we computed, for massless fields of
spin $s=0,1,2$ on the Kerr black hole ($M=1$), the maximum over $\omega$ of the energy
amplification $Z^2-1$ of Sec.~\ref{sec:Amp} as a function of $a$, for the most amplified modes,
$\ell=m=1$ for $s=0$~\cite{PressTeukolsky} and $s=1$, and $\ell=m=2$ for $s=2$~\cite{TeukolskyPress}. Two independent codes
were used: the publicly available routines of Ref.~\cite{BritoCardosoPani}, which integrate the
Teukolsky equation directly, and the Mano-Suzuki-Takasugi solutions~\cite{MST} of the Black Hole
Perturbation Toolkit~\cite{BHPToolkit}; they agree to $10^{-6}$ in relative terms or better.
For $s=0$ the value at $a=M$ was also computed directly, with the method for the extremal BH
of App.~\ref{sec:MethodExtremal}. Table~\ref{tab:KerrAmp} gives the result. For $s=0$ the
maximum agrees with that of Ref.~\cite{SiqueiraRichartz} and decreases by $4.6\%$ toward
extremality. For $s=1$ the maximum is reached at $a/M=0.99763$ and exceeds the
value at $a=M$ by $1.0\%$, far more than the numerical error; the value at $a=M$ itself agrees with
that of Ref.~\cite{CasalsLongoMicchi}.
For $s=2$ it
increases monotonically over the range computed, $1-a\ge10^{-10}$, toward the value at $a=M$
given by the asymptotic formula of Ref.~\cite{TeukolskyPress}. Earlier
computations quote the largest electromagnetic amplification for a spin close to, or at,
extremality (e.g.~\cite{TeukolskyPress,CasalsLongoMicchi}).

Maxima before extremality are also known in related settings: the growth
rate of the superradiant instability of a massive scalar field on the Kerr black hole, maximized
over the mass, is largest at $a/M\simeq0.997$~\cite{SiqueiraRichartz2022}; that of the
gravitational perturbations of Kerr-anti-de Sitter black holes of fixed horizon radius is largest
close to, but not at, extremality~\cite{CardosoDiasHartnettLehnerSantos}; and the maximum
amplification of the $\ell=m=1$ mode of a massless scalar field by singly spinning
Myers-Perry black holes in five to
seven dimensions is reached at a finite spin, in five dimensions below extremality~%
\cite{BritoMSc}.

\begin{table}[htbp]
\centering\small
\begin{tabular}{ccccc}
\hline
$s$ & $(\ell,m)$ & $a/M$ at the maximum & maximum & value at $a=M$ \\
\hline
0 & $(1,1)$ & $0.9872$ & $3.674\times10^{-3}$ & $3.504\times10^{-3}$ \\
1 & $(1,1)$ & $0.99763$ & $4.4095\times10^{-2}$ & $4.3640\times10^{-2}$ \\
2 & $(2,2)$ & none & --- & $1.3771$ \\
\hline
\end{tabular}
\caption{The maximum over $\omega$ of the energy amplification $Z^2-1$ of massless
fields of spin $s$ on the Kerr black hole ($M=1$), and the spin $a$ at which it is largest. For
$s=2$ it increases with $a$ for $1-a\ge10^{-10}$, and the last column gives its limit at $a=M$~%
\cite{TeukolskyPress}.}
\label{tab:KerrAmp}
\end{table}

\section{Near-extremal modulation of the fundamental mode}\label{sec:Modulation}

This appendix analyzes the zero-damped modes \eqref{ZDMTower} and the modulation
\eqref{ModulationLaw} of the fundamental mode near extremality, for $\lambda=0$, with $M=1$ as in
Sec.~\ref{sec:Setting};
App.~\ref{sec:ZDM} also defines the near-horizon quantities $\gamma_h$, $\eta_h$ and
$\Delta_\pm$ used elsewhere in the paper. We find the same modulation for the Kerr black
hole (App.~\ref{sec:ModulationKerr}), which shows that it is not specific to the
vector-vector perturbations.

\subsection{The zero-damped modes}\label{sec:ZDM}

At an extremal horizon $r_h$ is a double root of $F$, $F\simeq F_2\zeta^2$ with $\zeta=r-r_h$.
At the superradiant bound $\omega=\omega_{\rm SR}$ of the extremal BH, the radial equation~%
\eqref{Radial} reduces at leading order in $\zeta$ to
\begin{equation}\label{AdS2EquationV}
 \zeta^2R''+2\zeta R'+\gamma_hR=0 \,.
\end{equation}
This is the equation of a static charged scalar field on two-dimensional anti-de Sitter space, whose solutions behave as $R\sim\zeta^{-\Delta_\pm}$ with
\begin{equation}\label{DeltaPM}
 \Delta_\pm=\frac12\pm\sqrt{\frac14-\gamma_h} \,, \qquad \gamma_h=\eta_h^2-\frac{q_0}{F_2} \,.
\end{equation}
The two constants in $\gamma_h$ are\footnote{On the two-dimensional anti-de Sitter space of
\eqref{AdS2EquationV}, $\eta_h$ is the charge times the electric field: the $n_j$ are the
charges of the gauge fields $\Omega_j$ on the throat.}
\begin{equation}\label{EtaQ0}
 \eta_h=-\frac{c_h}{F_2}\sum_jn_j\frac{d\Omega_j}{dr}\bigg|_{r_h} \,, \qquad
 q_0=(-1)^n\prod_j(r_h^2+\xi_j^2)^{m_j}\,B \,,
\end{equation}
with $c_h=\prod_j(r_h^2+\xi_j^2)^{m_j+1}$, $\Omega_j(r)=\xi_j(1-\lambda r^2)/(r^2+\xi_j^2)$ and
\begin{equation}\label{BHorizon}
 B=\sum_{l=0}^{n-2}(-1)^lb_l\,r_h^{2l}
 -\sum_{k=1}^{n-1}\frac{(1+\lambda\xi_k^2)\xi_k^2u_kE^{(k)}}{r_h^2+\xi_k^2} \,.
\end{equation}
Here, $B$ is $X_n$ times the $b_l$ and $E^{(k)}$ terms of \eqref{VVPotential}, at
$x_n^2=-r_h^2$ and with the $b_l$ taken at $\omega=\omega_{\rm SR}$.
These definitions hold for any $\lambda$.

The zero-damped modes are the quasinormal modes that this near-horizon region
supports. We look for modes whose frequency tends to $\omega_{\rm SR}$ as $\kappa\to0$, and
write $\omega=\omega_*+\kappa\varpi$, with $\omega_*=\omega_{\rm SR}+\eta_h\kappa$ as in
\eqref{ModulationLaw} and $\varpi$ of order one. This scaling only says where we look; it does
not presuppose that such modes exist, nor where they lie. Both follow from matching two solutions of the radial
equation where they overlap, $\kappa\ll\zeta\ll r_h$.
\begin{itemize}
\item {\it Near region}, $\zeta\ll r_h$. Here the radial equation is \eqref{AdS2EquationV}
with the two effects of order $\kappa$ restored: the double root of $F$ split into the
outer and inner horizons, and $\omega\ne\omega_{\rm SR}$. Its solution that is ingoing at the
outer horizon is a hypergeometric function, and its connection formula gives its behavior
for $\zeta\gg\kappa$ as a sum of the two power solutions of \eqref{AdS2EquationV},
\begin{equation}\label{ThroatRatio}
 R\propto\zeta^{\Delta_+-1}
 +K\kappa^{2\Delta_+-1}\,\frac{\Gamma(\Delta_+-i\varpi)}{\Gamma(1-\Delta_+-i\varpi)}\,\zeta^{-\Delta_+} \,,
\end{equation}
with a constant $K$ that depends on neither $\kappa$ nor $\varpi$.
\item {\it Far region}, $\zeta\gg\kappa$. At leading order this is the extremal BH at
$\omega=\omega_{\rm SR}$. Its solution that satisfies the boundary condition at infinity
behaves as $c_-\zeta^{\Delta_+-1}+c_+\zeta^{-\Delta_+}$ for $\zeta\ll r_h$, with $c_+/c_-$
independent of $\kappa$ and $\varpi$.
\end{itemize}
Matching sets the coefficient of $\zeta^{-\Delta_+}$ in \eqref{ThroatRatio} equal to
$c_+/c_-$. If $\gamma_h<1/4$, the BF bound is respected, $\Delta_+$ is real and larger than
$\frac12$, and $\kappa^{2\Delta_+-1}\to0$. As $\kappa\to0$ the matching then holds only at the
poles of $\Gamma(\Delta_+-i\varpi)$, $\varpi=-i(N+\Delta_+)$, which is the tower \eqref{ZDMTower}. The same argument gives the zero-damped modes of the Kerr and
Reissner-Nordstr\"om black holes~\cite{Detweiler1980,Hod,YangEtAl,YangEtAl2,ZimmermanMark}. If
$\gamma_h>1/4$, $\kappa^{2\Delta_+-1}$ does not vanish but oscillates in $\ln\kappa$, and the
argument fails.

The matching argument is asymptotic: it predicts the tower as $\kappa\to0$, but
not how close to extremality a BH must be for the prediction to hold. We therefore also
compute the zero-damped modes from the full radial equation, for $(n_1,n_2)=(2,\pm2)$ with
$b/a=1.15$ and $2$, all of which have $\gamma_h<1/4$, and compare them with the prediction.
We locate each mode at one value of $q$ with a Chebyshev spectral method in the variable
$y=r_h/r$, which needs no starting value, and follow it in $q$ up to $q=0.999$, by the
shooting method of App.~\ref{sec:MethodQNM} or, where that jumps to a neighboring mode,
by the spectral method.
For the lowest mode we compute $-{\rm Im}\,\omega/\kappa$ and
$({\rm Re}\,\omega-\omega_{\rm SR})/\kappa$ at $0.995\le q\le0.999$, where $\omega$ is accurate
to $10^{-6}$. Then we fit each of them by a quadratic in $\kappa$ and find its value at $\kappa=0$. By
\eqref{ZDMTower} these values should coincide with $\Delta_+$ and $\eta_h$.
Table~\ref{tab:ZDM} compares them
with $\Delta_+$ and $\eta_h$ computed from \eqref{DeltaPM} and \eqref{EtaQ0} for
the extremal BH: $\Delta_+$ agrees to $1.4\times10^{-4}$
or better and $\eta_h$ to $8\times10^{-4}$. The first overtone ($N=1$, followed to
$q=0.999$ for $(2,2)$ and $0.995$ for $(2,-2)$) is spaced from the lowest mode by $1.003$ to
$1.026$ times $\kappa$, approaching $1$, the spacing $\kappa$ of successive $N$
in \eqref{ZDMTower}.

\begin{table}[htbp]
\centering
\small
\resizebox{\textwidth}{!}{\begin{tabular}{cc|cc|cc|c}%
\hline
$b/a$ & $(n_1,n_2)$ & $\Delta_+$ \eqref{DeltaPM} & $-{\rm Im}\,\omega/\kappa$ at $\kappa\to0$ & $\eta_h$ \eqref{EtaQ0} & $({\rm Re}\,\omega-\omega_{\rm SR})/\kappa$ at $\kappa\to0$ & gap$/\kappa$ \\
\hline
$1.15$ & $(2,2)$ & $1.034950$ & $1.034944$ & $0.3803$ & $0.3795$ & $1.003$ ($q=0.999$) \\
$1.15$ & $(2,-2)$ & $1.846250$ & $1.846250$ & $0.0658$ & $0.0658$ & $1.012$ ($q=0.995$) \\
$2$ & $(2,2)$ & $1.054724$ & $1.054864$ & $0.4273$ & $0.4270$ & $1.005$ ($q=0.999$) \\
$2$ & $(2,-2)$ & $1.773487$ & $1.773483$ & $0.3025$ & $0.3025$ & $1.026$ ($q=0.995$) \\
\hline
\end{tabular}}
\caption{The lowest zero-damped mode against the near-horizon quantities of the extremal
BH ($\lambda=0$, $M=1$). The columns $\Delta_+$ and $\eta_h$ are computed from
\eqref{DeltaPM} and \eqref{EtaQ0} for the extremal BH; the columns beside them are the
numerical values of the lowest mode extrapolated to $\kappa\to0$, which \eqref{ZDMTower}
predicts to equal them. The limits $\kappa\to0$ are quadratic extrapolations from
$q\ge0.995$; ``gap'' is $({\rm Im}\,\omega_0-{\rm Im}\,\omega_1)$ between the lowest mode and its
first overtone, at the largest $q$ reached.}
\label{tab:ZDM}
\end{table}

\subsection{The modulation law}\label{sec:ModulationLaw}

Let $\omega_f(q)$ denote the frequency of the fundamental mode, and define
\begin{equation}\label{PhiAndD}
 \Phi=-\frac{{\rm Im}\,\omega_f}{\kappa}-\Delta_+ \,, \qquad
 d={\rm Re}\,\omega_f-\omega_{\rm SR}-\eta_h\kappa={\rm Re}\,(\omega_f-\omega_*) \,.
\end{equation}
At $\Phi=N$, the $N$-th zero-damped mode of \eqref{ZDMTower} has the same imaginary part as
the fundamental mode: as it rises toward the real axis, it passes the fundamental mode
at a separation $d$ along the real axis, and each such passage adds one period to the modulation
below. The passages occur at $\kappa_N=|{\rm Im}\,\omega_f(\kappa_N)|/(N+\Delta_+)$; since
$|{\rm Im}\,\omega_f|$ tends to a nonzero limit at extremality (Table~\ref{tab:QNM}),
they accumulate there like $1/N$.

\runin{\it A heuristic derivation of \eqref{ModulationLaw}.} The matching of
App.~\ref{sec:ZDM} assumes $\omega-\omega_*=O(\kappa)$, that is, $\varpi$ of order one. At
the fundamental mode $\omega-\omega_*$ is of order one, and ${\rm Re}\,\varpi=d/\kappa$ and
${\rm Im}\,\varpi=-(\Phi+\Delta_+)$ are of order $1/\kappa$. The matching is then no longer
justified: at $\omega\ne\omega_{\rm SR}$ the horizon of the extremal BH is an irregular
singular point, and its solutions are sums of the two powers only for $\zeta\gg|\chi|$, with
$\chi$ of \eqref{ExtremalSeries}. At the fundamental mode $|\chi|/r_h\simeq0.2$ for $(2,2)$
and $1.0$--$1.3$ for $(2,-2)$, so that the overlap with $\zeta\ll r_h$ is narrow or absent. We assume
nevertheless that the quasinormal condition keeps its form: the coefficient of
$\zeta^{-\Delta_+}$ in \eqref{ThroatRatio} equals a function $G(\omega)$, fixed outside the
throat, that is smooth in $\omega$ and independent of $\kappa$, as $c_+/c_-$ is in
App.~\ref{sec:ZDM}. This assumption is what we test numerically below.

With $h=\Delta_+$, applying $\Gamma(z)\Gamma(1-z)=\pi/\sin\pi z$ to the numerator and the
denominator of the ratio in \eqref{ThroatRatio} gives
\begin{equation}\label{GammaRatio}
 \frac{\Gamma(h-i\varpi)}{\Gamma(1-h-i\varpi)}
 =-e^{-2\pi ih}\,\frac{\Gamma(h+i\varpi)}{\Gamma(1-h+i\varpi)}\,
 S(\varpi)\,,
 \qquad
  S(\varpi)\equiv
 \frac{1-e^{2\pi ih}e^{-2\pi\varpi}}{1-e^{-2\pi ih}e^{-2\pi\varpi}}\,.
\end{equation}
The poles of the left-hand side, the tower~\eqref{ZDMTower}, are carried by $S(\varpi)$.
The factor $\Gamma(h+i\varpi)/\Gamma(1-h+i\varpi)$ is smooth at the fundamental mode, where it is
$\simeq(i\varpi)^{2h-1}$ since $|\varpi|\gg1$. Combined with the $\kappa^{2h-1}$ of
\eqref{ThroatRatio}, it gives $\bigl(i(\omega-\omega_*)\bigr)^{2h-1}$, so that the power of
$\kappa$ cancels, and the quasinormal condition becomes
\begin{equation}\label{QNMConditionHeuristic}
 A(\omega)\,S(\varpi)=G(\omega) \,, \qquad
 A(\omega)=-Ke^{-2\pi ih}\bigl(i(\omega-\omega_*)\bigr)^{2h-1} \,.
\end{equation}
With $S=1$ its root $\omega_0$ depends smoothly on $\kappa$: it is the fundamental mode
without modulation. For ${\rm Re}\,\varpi=d/\kappa\gg1$,
$S=1-2i\sin(2\pi h)\,e^{-2\pi\varpi}+O(e^{-4\pi\varpi})$, and to first order in
$e^{-2\pi\varpi}$ the root moves to $\omega_0+\delta\omega$ with
\begin{equation}\label{CHeuristic}
 \delta\omega\simeq\mathcal{C}\,e^{-2\pi(\omega_0-\omega_*)/\kappa}
 =\mathcal{C}\,e^{-2\pi d/\kappa}e^{2\pi i(\Phi+\Delta_+)} \,, \qquad
 \mathcal{C}=\frac{2i\sin(2\pi h)\,A(\omega_0)}{(A-G)'(\omega_0)} \,,
\end{equation}
which is \eqref{ModulationLaw}. It predicts: (i) a period one in $\Phi$;
(ii) an amplitude $e^{-2\pi d/\kappa}=e^{-d/T_H}$, a Boltzmann factor of the distance $d$ at the
Hawking temperature $T_H=\kappa/2\pi$; (iii) a phase of ${\rm Im}\,\delta\omega$ lagging that of ${\rm Re}\,\delta\omega$
by a quarter period, so that the mode spirals counterclockwise as $\Phi$ grows; and (iv) a
coefficient $\mathcal{C}$ independent of $\kappa$. It does not give the value of
$\mathcal{C}$, which depends on $G$; we fit it instead to the numerical data below.

\runin{\it Test.} We test the four predictions on the co-rotating fundamental
mode, followed up to $q=0.995$ ($b/a=1.15$) and $0.9975$ ($b/a=2$) with ten points per period
of $\Phi$. As in \eqref{CHeuristic}, we write the frequency as the sum of a smooth trend
$\omega_0(q)$ and the modulation $\delta\omega$. We fit this sum in windows two periods wide,
taking $\omega_0(q)$ to be a cubic polynomial in $q$ and $\delta\omega$ to be given by
\eqref{ModulationLaw}. The only free parameter of the law is $\mathcal{C}$. Its period and
envelope are fixed by $\Phi$ and $d$ of \eqref{PhiAndD}, which follow from the computed
frequency, $\kappa$ and Table~\ref{tab:ZDM}.
We estimate the numerical error $\sigma$ of $\delta\omega$ by its largest change when the computation is repeated with a larger
expansion order at the horizon, a tighter tolerance of the integration, or a later start of
the integration.

\begin{figure}[htbp]
\centering
\includegraphics[width=\textwidth]{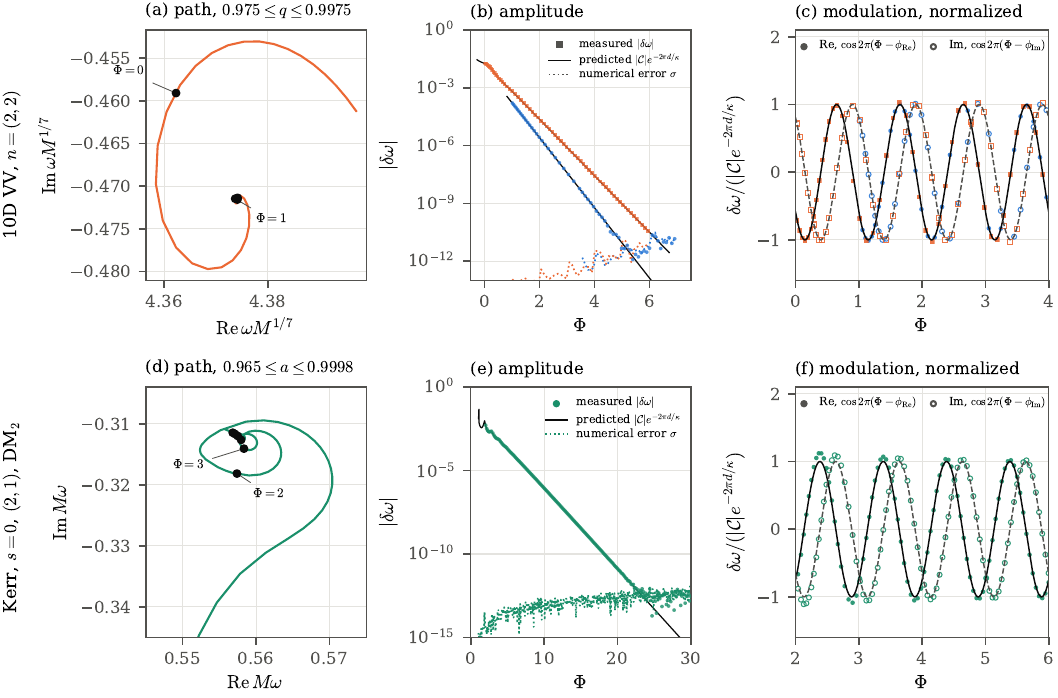}
\caption{Near-extremal modulation of a damped mode. Top row: the ten-dimensional
VV mode $(n_1,n_2)=(2,2)$ ($\lambda=0$, $M=1$; $b/a=1.15$ blue, $2$ orange). Bottom row: the third
damped mode of the Kerr black hole, $s=0$, $(\ell,m)=(2,1)$ ($M=1$). $\Phi$ is that of
\eqref{PhiAndD}, with $h$ in place of $\Delta_+$ for Kerr; the $N$-th passage of the
zero-damped tower is at $\Phi=N$. (a, d) The path of the mode in the complex plane as the
BH approaches extremality, with dots at $\Phi=0,1,2,\dots$ (top: $b/a=2$ only; for
$b/a=1.15$ the modulation is too small to be seen). (b, e) The size $|\delta\omega|$ of the
modulation (symbols), the prediction $|\mathcal{C}|e^{-2\pi d/\kappa}$ (black lines;
$|\mathcal{C}|=1.0$, $0.8$ and $1.74$) and the numerical error $\sigma$ (dotted; in ten
dimensions computed only for $q>0.99$). (c, f) The modulation divided by
$|\mathcal{C}|e^{-2\pi d/\kappa}$, at the points where it exceeds $30\sigma$: real part
(filled symbols) and imaginary part (open symbols), with $\cos2\pi(\Phi-\phi)$ for the fitted
phases $\phi$ (lines).}
\label{fig:Modulation}
\end{figure}

The top row of Fig.~\ref{fig:Modulation} shows the outcome.
(i) Divided by $|\mathcal{C}|e^{-2\pi d/\kappa}$, the modulation of both families is a
sinusoid of period one in $\Phi$ (panel (c)).
(ii) Its size $|\delta\omega|$ follows $|\mathcal{C}|e^{-2\pi d/\kappa}$, which
is $1.7\times10^{-4}$ ($b/a=1.15$) and $6.8\times10^{-4}$ ($b/a=2$) at $\Phi=1$ and
falls by a factor of about $70$ and $30$ per passage (panel (b)). The measured points stay on the
prediction down to a modulation as small as $10^{-11}$ ($b/a=1.15$, $\Phi\simeq5$) and
$4\times10^{-11}$ ($b/a=2$, $\Phi\simeq6$). Beyond that,
the prediction falls
below $\sigma$ and the points stay at the level of $\sigma$.
(iii) The path of the mode turns once, counterclockwise, per passage (panel (a)), and the fitted
phases of the real and imaginary parts, $-0.35$ and $-0.10$, are a quarter period apart (panel (c)).
(iv) In every window in which the predicted modulation at its center exceeds $10\sigma$,
the fit gives the same $\mathcal{C}$, with $|\mathcal{C}|\simeq1.0$ ($b/a=1.15$) and
$0.80$ to $0.82$ ($b/a=2$) and the
phases above, while $e^{-2\pi d/\kappa}$ falls by about eight orders of magnitude.
This last point tests the assumption of the derivation: the condition
\eqref{QNMConditionHeuristic}, with a $G$ independent of $\kappa$, describes the data with one
constant per family. For the counter-rotating modes $d=2.5$ to $3.4$, and
$e^{-2\pi d/\kappa}$ is below $10^{-16}$ already at the first passage; these modes approach their
extremal values monotonically (Fig.~\ref{fig:QNM}).

These results show that the modulation is not a simple avoided crossing of the
fundamental mode with a single zero-damped mode. The effect of such a crossing would be
strongest when that mode passes, at integer $\Phi$, and would fall off as a power of the
distance between the two modes. Instead, the amplitude of the modulation is the same at a
passage and halfway between two passages (panel (c)), and it falls off exponentially, as
$e^{-2\pi d/\kappa}$ (panel (b)). The modulation is rather an effect of the whole tower, and
can be read as the sum of the avoided crossings with all its members: as the tower slides
past the mode, each passage adds one period of the modulation and one turn of
the spiral of panel~(a).

\subsection{Comparison with the Kerr black hole}\label{sec:ModulationKerr}

The near-extremal Kerr black hole has the same structure. Let
$\delta^2=\frac74m^2-(s+\frac12)^2-{}_sA_{\ell m}$, with the angular eigenvalue at $a=M$,
$a\omega=m/2$~\cite{YangEtAl}; it is the counterpart of $\gamma_h-\frac14$. For $\delta^2<0$ its
spectrum consists of a few damped modes and a tower of zero-damped modes
$\omega\simeq m\Omega_H+m\kappa-i(N+h)\kappa$ with $h=\frac12+|\delta|$~%
\cite{Hod,YangEtAl,YangEtAl2,CookZalutskiy}, which takes the place of $\Delta_+$. We computed
its quasinormal modes with Leaver's continued fractions~\cite{Leaver} and tested the law as in
App.~\ref{sec:ModulationLaw}, with $\sigma$ the change of the frequency when the depth of the
continued fraction is doubled. The bottom row of Fig.~\ref{fig:Modulation} shows the clearest
case, the third damped mode of $s=0$, $(\ell,m)=(2,1)$, whose path Yang et al.~\cite{YangEtAl2} describe
as a spiral. It follows the law over some twenty passages, while the envelope falls from
$5\times10^{-3}$ to $10^{-12}$. Its prefactor, $|\mathcal{C}|\simeq1.74$, varies by about
$10\%$ over this range, and the prefactor and the phases differ from mode to mode
(Table~\ref{tab:Kerr}).

The main difference from ten dimensions is how visible the modulation is. The
$N$-th passage occurs at $\kappa_N\simeq|{\rm Im}\,\omega|/(N+h)$, where the amplitude is
about $e^{-2\pi(N+h)d/|{\rm Im}\,\omega|}$. Two factors of it decide what can be seen:
\begin{itemize}
\item {\it The amplitude at the first passage}, $e^{-2\pi hd/|{\rm Im}\,\omega|}$. For the
ten-dimensional fundamental mode, $d/|{\rm Im}\,\omega|\simeq0.5$--$0.7$ and
$h=\Delta_+\simeq1.03$--$1.05$, so that it is about $10^{-2}$. For Kerr, $h$ is larger,
$2.4$--$2.6$ for the modes of Table~\ref{tab:Kerr}. Even at a similar
$d/|{\rm Im}\,\omega|=0.73$ (the second least damped mode of $s=0$, $(\ell,m)=(2,1)$), the
amplitude is then only $7\times10^{-6}$. The least damped Kerr modes usually have
$d/|{\rm Im}\,\omega|\gtrsim2$, and their modulation is far below any numerical precision;
the visibly modulated Kerr modes are more strongly damped ones, with $d/|{\rm Im}\,\omega|$
down to $0.2$.
\item {\it The decrease per passage}, $e^{-2\pi d/|{\rm Im}\,\omega|}$, which depends on
$d/|{\rm Im}\,\omega|$ alone. In ten dimensions it is $(1.4$--$3.4)\times10^{-2}$, and the
modulation reaches $\sigma$ after about five passages. For the Kerr mode of
Fig.~\ref{fig:Modulation}, with $d/|{\rm Im}\,\omega|=0.18$, it is $0.32$. Its modulation
stays above $\sigma$ for some twenty passages, and its spiral shows several turns.
\end{itemize}

\begin{table}[htbp]
\centering
\small
\resizebox{\textwidth}{!}{\begin{tabular}{lccccc}
\hline
mode & $h=\frac12+|\delta|$ & $d/|{\rm Im}\,\omega|$ & $|\mathcal{C}|$ (Re/Im) & phase (Re/Im) & Re$-$Im \\
\hline
$s=0$, $(2,1)$, DM$_2$ & $2.596$ & $0.18$ & $1.743/1.742$ & $+0.386/-0.364$ & $-0.250$ \\
$s=-2$, $(2,1)$, DM$_1$ & $2.419$ & $0.34$ & $0.314/0.314$ & $-0.147/+0.103$ & $-0.250$ \\
$s=0$, $(2,1)$, DM$_1$ & $2.596$ & $0.73$ & $1.903/1.897$ & $-0.200/+0.050$ & $-0.250$ \\
$s=0$, $(2,1)$, DM$_0$ & $2.596$ & $2.87$ & --- & --- & --- \\
$s=-2$, $(2,1)$, DM$_0$ & $2.419$ & $1.99$ & --- & --- & --- \\
\hline
\end{tabular}}
\caption{The modulation law for the damped modes of the Kerr black hole,
$s=0$ and $-2$, $(\ell,m)=(2,1)$ ($M=1$; $d/|{\rm Im}\,\omega|$ at $a=0.998$); DM$_k$ is the
$(k+1)$-th damped mode, counted from the least damped. For DM$_0$ of both spins the
predicted modulation is below the numerical error. For DM$_1$ of $s=0$ the values come from a
single fit over $1.5\le\Phi\le4.1$, where its modulation is below $10^{-8}$.}
\label{tab:Kerr}
\end{table}

\subsection{Open issues and relation to earlier work}

We summarize here the open issues of this appendix and the relation of its results to earlier work.

The main open issue is that the derivation of the law \eqref{ModulationLaw} in
App.~\ref{sec:ModulationLaw} is heuristic. The matching of the throat to the exterior is
justified only for $\omega-\omega_*=O(\kappa)$, and we have not carried it out at the
fundamental mode, where $\omega-\omega_*$ is of order one and the two regions overlap little or
not at all. We have instead assumed that the quasinormal condition keeps the
form~\eqref{QNMConditionHeuristic}, with a function $G(\omega)$ that is smooth in $\omega$ and
independent of $\kappa$. No derivation in this paper establishes this assumption; it is
supported only by the agreement of its four predictions with the numerical data, (iv) in
particular.

The same gap leaves the coefficient $\mathcal{C}$ undetermined. The predictions (i)--(iv),
including the independence of $\mathcal{C}$ from $\kappa$, follow from the form of the
condition alone, but the value of $\mathcal{C}$ given by \eqref{CHeuristic} depends on $G$,
which only an actual connection of the throat to the exterior would give. In this paper
$\mathcal{C}$ is therefore a constant fitted to the data, one for each family: the law
predicts how the modulation varies with $q$, but not its overall size.

Finally, the law is the first order of an expansion in $e^{-2\pi d/\kappa}$. It does not
describe the exchange of roles between a damped and a zero-damped mode~\cite{YangEtAl2,CavalcanteRichartzDaCunha2024},
where the modulation is no longer small.

Near-extremal behavior of this kind has been seen before, mostly for the
Kerr black hole. Damped modes of the Kerr black hole that move in spirals as extremality is
approached were found for $s=0$~\cite{YangEtAl2}, where the first jumps of such a spiral were
traced to the passing zero-damped modes, and for gravitational
perturbations~\cite{CookZalutskiy}. Repeated repulsions between damped and
zero-damped modes, accumulating toward extremality, have been reported for the Kerr and
Kerr-Newman black holes~%
\cite{YangEtAl2,DiasEtAl2022,DaveyDiasSantos,CavalcanteRichartzDaCunha,CavalcanteRichartz,ZhaoEtAl},
and the damped modes of Kerr have been seen to form knots~\cite{LoSabaniCardoso}. In higher
dimensions, repulsions between photon-sphere and near-horizon modes have been studied for
rotating de Sitter black holes with equal angular momenta~\cite{DaveyDiasRodgersSantos}.

The law \eqref{ModulationLaw} makes this picture quantitative. Each
passage of a zero-damped mode adds one counterclockwise turn to the spiral, and the size of
the turns decreases as $e^{-2\pi d/\kappa}=e^{-d/T_H}$. The same factor tells which damped
modes are visibly modulated. These are the modes with a small $d/|{\rm Im}\,\omega|$, whose real
part lies close to $\omega_*$ compared with their damping. In ten dimensions the co-rotating
modes are of this kind, and the counter-rotating ones are not. For the Kerr black hole
the law describes the spiral of~\cite{YangEtAl2} over some twenty passages
(App.~\ref{sec:ModulationKerr}).

\section{Onsets at large azimuthal number}\label{sec:LargeQ}

This appendix supports the statements of Sec.~\ref{sec:AdSOnset} about the modes of large azimuthal number, $|n_1|+|n_2|\gg1$, for
$\lambda=-1$, $\xi_0=1$.
Appendix~\ref{sec:LargeQSmall} treats small BHs, App.~\ref{sec:LargeQFinite} extends the analysis to BHs of
any fixed size, and App.~\ref{sec:LargeQThroat} examines the throat of nearly extremal BHs. Appendix~\ref{sec:LargeQEarlier} relates the results to earlier work.

\subsection{Small \texorpdfstring{black holes}{black holes}}\label{sec:LargeQSmall}

The onset frequency of a small BH tends to the lowest normal mode of anti-de Sitter space
with the quantum numbers of the mode, $\omega_{\rm SR}=L+9$ with
$L=\ell_1+\ell_2=|n_1|+|n_2|-2$~\cite{Fpaper}. Table~\ref{tab:SmallQ} confirms it at
$r_A=0.05$ for several pairs $(n_1,n_2)$, to $4\times10^{-8}$ or better for co- and
counter-rotating pairs.

Two remarks on the bound stated at the end of Sec.~\ref{sec:OnsetCounter}. The $\Omega^{\rm H}_i$ of \eqref{Horizon} are the angular velocities with
respect to the frame that does not rotate at infinity, as in~\cite{HawkingReall,GPP}. And reaching the
bound takes arbitrarily high azimuthal numbers: the closer a BH is to it,
the higher the azimuthal number needed. For a small BH with $(\Omega^{\rm H}_1,\Omega^{\rm H}_2)=(0.5,1.02)$ and $n_1=2$, the azimuthal number
needed is $|n_2|>400$, far beyond the modes we compute ($\bar n\le24$).

\begin{table}[htbp]
\centering
\small
\begin{tabular}{cccccc}
\hline
$(n_1,n_2)$ & $b/a$ & $r_A$ & $\omega_{\rm SR}$ at the onset & $L+9$ & difference \\
\hline
$(2,2)$ & $2$ & $0.05$ & $10.999999981$ & $11$ & $-1.855\times10^{-8}$ \\
$(2,2)$ & $2$ & $0.03$ & $10.999999999$ & $11$ & $-5.283\times10^{-10}$ \\
$(2,-2)$ & $2$ & $0.05$ & $10.999999960$ & $11$ & $-3.994\times10^{-8}$ \\
$(5,2)$ & $2$ & $0.05$ & $13.999999997$ & $14$ & $-2.764\times10^{-9}$ \\
$(9,2)$ & $2$ & $0.05$ & $17.999999999$ & $18$ & $-5.845\times10^{-10}$ \\
$(2,9)$ & $2$ & $0.05$ & $17.999999999$ & $18$ & $-5.722\times10^{-10}$ \\
$(5,-2)$ & $2$ & $0.05$ & $13.999999997$ & $14$ & $-3.080\times10^{-9}$ \\
$(5,2)$ & $1.15$ & $0.05$ & $13.999999997$ & $14$ & $-2.725\times10^{-9}$ \\
\hline
\end{tabular}
\caption{The onset of small BHs against the normal mode $L+9$, $L=|n_1|+|n_2|-2$,
including unequal and opposite azimuthal numbers.}
\label{tab:SmallQ}
\end{table}

\subsection{\texorpdfstring{Black holes}{Black holes} of finite size}\label{sec:LargeQFinite}

This subsection treats the ten-dimensional BH and the co-rotating modes
$n_1=n_2\equiv\bar n$, $\ell_1=\ell_2=\bar n-1$, of Sec.~\ref{sec:OnsetCoRotating}, for which
$L=2\bar n-2$ and the small-BH threshold is $\bar\Omega\xi_0=1 + 7/(2\bar n)$. We expect
the same behavior in the other cases, for unequal azimuthal numbers and in other dimensions,
but have checked it numerically only in this one.

The argument of~\cite{KLR}, a WKB analysis of a single radial equation, does not carry over
directly, since our separation constants $b_l$ depend on $\omega$ and on the rotation parameters.
The following argument does. (a) The angular equations do not contain the mass $M$:
$X_\mu$ ($\mu<n$) in \eqref{Xmu} is independent of it, so $b_l(\omega)$ is the same function as
for $M=0$. (b) For $M=0$ the problem is anti-de Sitter space itself, whose spectrum is
$\omega=L+9+2p$, $p=0,1,2,\dots$, whatever the $\xi_i$. (c) The onset problem, at $\omega=\omega_{\rm SR}$, is a real
boundary value problem, regular at the horizon and normalizable at infinity, and differs
from the $M=0$ one only through $M$ in $X_n$. Far from the BH, $r\gg\xi_i$, the lowest
normal mode is $R\propto r^L(1+r^2)^{-(L+9)/2}$, peaked at $r^2\simeq L/9$; weighted as in the
first-order shift, at $r^2\simeq(L+4)/6$. There the relative size of the mass term,
$2Mr/F\sim2M/r^9$, falls as $M\bar n^{-9/2}$. (d) Closer in, the solution is suppressed under
the barrier: the inner boundary condition (regularity at the horizon)
affects it only through a factor of order $(\xi_2/r_{\rm peak})^{2L+7}$, exponentially
small in $\bar n$, as in~\cite{KLR}. Hence the onset tends to the anti-de Sitter normal mode at
large $\bar n$ for a BH of any fixed size, with a correction that decreases as a power of
$\bar n$.
The estimate (c) applies once $r_{\rm peak}\gg\xi_2$; since
$r_{\rm peak}\simeq1.8$--$2.4$ at $\bar n=16$ and $3.7$--$4.7$ at $\bar n=64$, the asymptotic regime
begins at $\bar n$ of several tens. The argument uses the azimuthal numbers only through
$L$, and so applies also to unequal ones.
The argument assumes that the BF bound is respected in the throat; when it is not, the throat adds
onsets of its own near extremality (App.~\ref{sec:LargeQThroat}).

Table~\ref{tab:LargeQ} gives the deviation of the computed onset from the threshold. The
computation is demanding at large $\bar n$ (for the angular constants see the end of
App.~\ref{sec:MethodPolar}), and Tables~\ref{tab:LargeQ} and~\ref{tab:GammaLargeQ} keep only the results that agree at two
resolutions (to $10^{-9}$ for the onset, $10^{-6}$ for $\gamma_h$) and vary smoothly with
$\bar n$: $\bar n\le24$ for $b/a=2$ ($\bar n\le20$ at $r_A=2$), and, for $b/a=1.15$, whose
second angular interval is narrow, $\bar n\le16$ ($r_A\le1$) and $\bar n\le12$ ($r_A=2$). The
deviation decreases as a power of $\bar n$ at every size. At $r_A=0.3$ it falls as $\bar n^{-4.4}$ to
$\bar n^{-4.5}$, in agreement with (c). At $r_A=1$ it falls as $\bar n^{-4.0}$ to $\bar n^{-4.2}$ for
$b/a=2$ and as $\bar n^{-4.5}$ for $b/a=1.15$. At $r_A=2$ it falls more slowly, as about
$\bar n^{-3.3}$ from $\bar n=12$ on, because $r_{\rm peak}$ is not yet large compared with
$\xi_2\simeq0.99$.

These results support the statement of Sec.~\ref{sec:OnsetCoRotating} that nearly
extremal BHs of every size are unstable to modes of large $\bar n$. For $b/a=2$ the
computed onsets of $\bar n=12$ to $20$ lie below their thresholds, and hence below the
extremal curve, at $r_A=0.3$, $1$ and $2$, and the computed curve of $\bar n=9$ already
reaches $r_A=3.26$ (Table~\ref{tab:Onset}). For $b/a=1.15$ the modes we can compute cover
only BHs up to $r_A\simeq1.4$, where the threshold of $\bar n=16$ meets the extremal curve.
Larger BHs of either family require modes we did not compute, and for them the statement rests on the argument above.

\begin{table}[htbp]
\centering
\small
\resizebox{\textwidth}{!}{\begin{tabular}{ccccccc}
\hline
$b/a$ & $r_A$ & $\bar n=9$ & $12$ & $16$ & $20$ & $24$ \\
\hline
$2$ & $0.3$ & $-1.493\times10^{-6}$ & $-4.188\times10^{-7}$ & $-1.168\times10^{-7}$ & $-4.325\times10^{-8}$ & $-1.918\times10^{-8}$ \\
$2$ & $1$ & $-3.007\times10^{-3}$ & $-9.487\times10^{-4}$ & $-2.973\times10^{-4}$ & $-1.187\times10^{-4}$ & $-5.540\times10^{-5}$ \\
$2$ & $2$ & $-1.466\times10^{-2}$ & $-4.803\times10^{-3}$ & $-1.840\times10^{-3}$ & $-8.773\times10^{-4}$ & --- \\
$1.15$ & $0.3$ & $-1.483\times10^{-6}$ & $-4.164\times10^{-7}$ & $-1.162\times10^{-7}$ & --- & --- \\
$1.15$ & $1$ & ended & $-1.383\times10^{-3}$ & $-3.757\times10^{-4}$ & --- & --- \\
$1.15$ & $2$ & ended & ended & ended & ended & ended \\
\hline
\end{tabular}}
\caption{The deviation $\bar\Omega_{\rm onset}\xi_0-(2\bar n+7)/(2\bar n)$ of the onset of the co-rotating
mode $(\bar n,\bar n)$, $\ell_i=\bar n-1$, from its small-BH threshold, at fixed areal radius $r_A$.
``ended'': the onset curve has already ended on the curve of extremal BHs at a smaller $r_A$;
``---'': not computed reliably.}
\label{tab:LargeQ}
\end{table}

\subsection{The throat}\label{sec:LargeQThroat}

The exponent $\gamma_h$ of the extremal BH (App.~\ref{sec:ZDM}) generally grows with $\bar n$
(Table~\ref{tab:GammaLargeQ}). For $b/a=2$ it exceeds $1/4$ for $\bar n\ge16$ at the three sizes
$r_A=0.3$, $1$, $2$, and for both ratios at small $r_A$ (among the modes of Fig.~\ref{fig:Onset},
for $b/a=2$, $\bar n=9$ up to $r_A\simeq0.51$, $\bar n=8$ up to $0.35$ and $\bar n=7$ up to $0.06$; for
$b/a=1.15$, $\bar n=9$ up to $0.23$); $\gamma_h$ need not be monotonic in $r_A$. For $b/a=1.15$ at $r_A=1$ and $2$ it stays below $1/4$ in the
range we can compute.

When $\gamma_h>1/4$, the solution of the radial equation at $\omega=\omega_{\rm SR}$
oscillates in the throat of a nearly extremal BH as $\zeta^{-1/2}\cos(\delta_h\ln\zeta+\phi)$,
$\delta_h=\sqrt{\gamma_h-1/4}$. The throat extends over about $\ln(1/\epsilon)$ in $\ln\zeta$,
$\epsilon=(r_h-r_-)/r_h$, and the onset problem at $\omega=\omega_{\rm SR}$ is a real boundary
value problem. Each time $\ln(1/\epsilon)$ grows by $\pi/\delta_h$, the solution regular at the
horizon therefore gains a node in the throat, and then a new mode that is regular at the
horizon and normalizable at infinity appears.
The onsets thus accumulate at extremality, at $\epsilon_k$
with $\ln\epsilon_k-\ln\epsilon_{k+1}\to\pi/\delta_h$. The argument fixes their spacing, not their
position.

For axisymmetric perturbations of a massive scalar field the relation
between a violated bound and an instability is known~\cite{DMRS,DurkeeReall} (see the end of
this appendix); here the oscillation argument
is applied to the superradiant modes, at $\omega=\omega_{\rm SR}$.
Among the modes of Fig.~\ref{fig:Onset}, we find onsets near extremality besides the
first one for $\bar n=7$, $8$, $9$ at small $r_A$, down to $\epsilon=1.3\times10^{-9}$. All of
them lie at sizes where $\gamma_h>1/4$; where $\gamma_h<1/4$ there are none.
At several sizes $r_A$ we compare the spacings $\ln\epsilon_k-\ln\epsilon_{k+1}$ of the
onsets we find (we search down to $\epsilon=10^{-9}$) with $\pi/\delta_h$, $\delta_h$ taken from the
extremal BH of that size. The relative difference decreases roughly in proportion to
$\epsilon_k$,
and is at most about $10\,\epsilon_k$.
For $\bar n\ge16$ the accumulation follows from the argument; we have not computed
it. At every one of these onsets a mode becomes unstable as the rotation increases
(App.~\ref{sec:MethodOnsets}); this direction is found numerically and is not a consequence
of the argument.

The BHs concerned are already unstable to the same mode through its
first onset: they lie on the unstable side of its onset curve. For the modes of
Fig.~\ref{fig:Onset} they are far smaller than the end of that curve (Table~\ref{tab:Onset}),
where the curve lies well below the extremal curve (at these sizes the first onset is at
$\epsilon\ge0.99$); for the higher modes with $\gamma_h>1/4$ in Table~\ref{tab:GammaLargeQ} the
computed first onsets (Table~\ref{tab:LargeQ}) lie below the extremal curve at the same
size. For the modes and sizes we computed, the throat therefore does not change which BHs are unstable.
It adds unstable modes, whose number grows as $(\delta_h/\pi)\ln(1/\epsilon)$.
The
exactly extremal BH, whose horizon is degenerate, is outside the argument; it is covered
by the energy argument of~\cite{GHIW}.

The bound is
violated for $\lambda=0$ as well: for the BHs of Sec.~\ref{sec:HigherModes}, beyond $(4,4)$, $\gamma_h$ grows along the co-rotating modes $(n_1,n_1)$ and exceeds $1/4$ from $(7,7)$ on
($b/a=2$) and from $(9,9)$ on ($b/a=1.15$), while it stays negative for the counter-rotating
modes $(n_1,-n_1)$, $n_1\le12$. However, we find no instability from this
violation: the fundamental modes of $(8,8)$ to $(10,10)$ ($b/a=2$) and of
$(9,9)$ and $(10,10)$ ($b/a=1.15$) remain damped up to $1-q=2\times10^{-5}$
($3.5\times10^{-5}$ for $b/a=1.15$), the closest to extremality we have computed, and
that of $(7,7)$ ($b/a=2$), followed to $q=0.995$, is damped as well.
For the former, over the range we computed, the damping rate decreases in proportion to
$\kappa$, with ${\rm Im}\,\omega\simeq-\kappa/2$, and ${\rm Re}\,\omega$ approaches $\omega_{\rm SR}$.%
\footnote{For the extremal Kerr black hole, modes of this kind accumulate at the superradiant
bound into a branch point~\cite{CasalsGrallaZimmerman,CasalsLongoMicchi}, and a perturbation then
decays only as a power law while its derivatives transverse to the horizon
grow~\cite{CasalsGrallaZimmerman,GrallaZimmermanCritical}, as they do for axisymmetric perturbations~\cite{AretakisHorizon,LuciettiReall}. We have not examined whether the extremal
BH here behaves in the same way.}

\begin{table}[htbp]
\centering
\small
\begin{tabular}{ccccccc}
\hline
$b/a$ & $r_A$ & $\bar n=9$ & $12$ & $16$ & $20$ & $24$ \\
\hline
$2$ & $0.3$ & $\mathbf{0.580}$ & $\mathbf{1.736}$ & $\mathbf{4.080}$ & $\mathbf{7.335}$ & $\mathbf{11.499}$ \\
$2$ & $1$ & $-0.165$ & $0.199$ & $\mathbf{1.032}$ & $\mathbf{2.262}$ & $\mathbf{3.887}$ \\
$2$ & $2$ & $-0.296$ & $-0.072$ & $\mathbf{0.483}$ & $\mathbf{1.330}$ & --- \\
$1.15$ & $0.3$ & $0.159$ & $\mathbf{0.913}$ & $\mathbf{2.524}$ & --- & --- \\
$1.15$ & $1$ & $-0.351$ & $-0.334$ & $-0.174$ & --- & --- \\
$1.15$ & $2$ & $-0.238$ & $-0.305$ & --- & --- & --- \\
\hline
\end{tabular}
\caption{The exponent $\gamma_h$ (App.~\ref{sec:ZDM}) of the extremal BH of areal
radius $r_A$ ($\lambda=-1$), for the co-rotating mode $(\bar n,\bar n)$, $\ell_i=\bar n-1$. Values
in bold exceed $1/4$: there the BF bound is violated. ``---'': not computed reliably.}
\label{tab:GammaLargeQ}
\end{table}

\subsection{Relation to earlier work}\label{sec:LargeQEarlier}

The accumulation of the onsets of high azimuthal number at the bound of Hawking
and Reall (Apps.~\ref{sec:LargeQSmall} and~\ref{sec:LargeQFinite}) was found at every size for the tensor modes with equal angular
momenta~\cite{KLR} and for scalar-type modes of Kerr-AdS in four and five
dimensions~\cite{CardosoDiasHartnettLehnerSantos}. Every BH beyond the bound is unstable, in
the sense of a negative canonical energy~\cite{GHIW}. The same kind of instability is proved for extremal
Myers-Perry-AdS black holes under conditions on the near-horizon
geometry~\cite{HollandsIshibashi}.

The VV modes behave in the same way. The onset of a small BH tends to the anti-de Sitter normal mode
for every pair $(n_1,n_2)$ (App.~\ref{sec:LargeQSmall}). At any fixed size it does so as $\bar n$
grows. We show this by the argument (a)--(d), which replaces the WKB analysis
of~\cite{KLR} and uses that the angular equations do not contain $M$. We confirm it numerically
for the co-rotating modes up to $\bar n=24$ (App.~\ref{sec:LargeQFinite}). The argument applies
equally to unequal azimuthal numbers. Since the two angular velocities differ, the bound of
Hawking and Reall is then reached through modes with unequal azimuthal numbers
(Sec.~\ref{sec:OnsetCounter}).

A violation of the BF bound (App.~\ref{sec:LargeQThroat}) was found to give an
instability near extremality for
axisymmetric perturbations of a massive scalar field~\cite{DMRS,DurkeeReall}. For
gravitational perturbations of extreme black holes the same was conjectured for perturbations
that, for our black holes, have $n_1=n_2=0$~\cite{DurkeeReall}.
For extremal Kerr-AdS black holes in four dimensions, gravitational perturbations
of the near-horizon geometry violate the bound if their azimuthal number $m$ is close to $\pm\ell$
and the BH is smaller than a critical size, which increases with $\ell$~\cite{DiasSantosStein}.
The VV modes behave similarly: the bound is violated at small sizes, and over a wider range of
sizes for larger $\bar n$ (App.~\ref{sec:LargeQThroat}).

\bibliographystyle{JHEP}
\bibliography{refs}

\end{document}